\documentclass[
 reprint,
 superscriptaddress,
 amsmath,amssymb,
 aps,
 longbibliography,
 prb
]{revtex4-2}

\usepackage[caption=false]{subfig}
\usepackage{graphicx}
\usepackage{dcolumn}
\usepackage{bm}
\usepackage[dvipsnames]{xcolor}
\usepackage[normalem]{ulem}
\usepackage{comment}
\usepackage{braket}
\includecomment{Luca}
\usepackage{comment}
\usepackage {hyperref}
\hypersetup{
    colorlinks = true,
    linkcolor = blue,
    anchorcolor = blue,
    citecolor = blue,
    filecolor = blue,
    urlcolor = blue
    }
\DeclareMathAlphabet{\mathpzc}{OT1}{pzc}{m}{it}

\newcommand{\R}{\mathbb{R}}

\begin{document}

\preprint{APS/123-QED}




\title{Spectral and Diffraction Properties of Optical Fourier Quasicrystals}

\author{Riccardo Franchi}
\affiliation{Department of Electrical \& Computer Engineering, Boston University, Boston, Massachusetts 02215, USA}

\author{Lior Alon}
\affiliation{Department of Mathematics, Ben-Gurion University of the Negev, Beer-Sheva, Israel}

\author{Luca Dal Negro}
\email{dalnegro@bu.edu}
\affiliation{Department of Electrical \& Computer Engineering, Boston University, Boston, Massachusetts 02215, USA}
\affiliation{Department of Physics, Boston University, Boston, Massachusetts 02215, USA}
\affiliation{Division of Materials Science \& Engineering, Boston University, Brookline, Massachusetts 02446, USA}

\date{\today}

\begin{abstract}
We investigate the structural and wave transport properties of optical Fourier quasicrystals consisting of planar arrays of resonant electric dipoles and study their spectral gaps and scattering resonances using the vectorial Green’s matrix method for both transverse magnetic and transverse electric polarization. By systematically comparing against benchmark periodic (triangular) and quasiperiodic (Penrose) lattices, we demonstrate that Fourier quasicrystals support several distinctive features, such as the co-existence of pseudo-gaps and exponentially localized modes in the strong scattering regime with power-law statistics of the complex level spacing. Moreover, in the weak scattering regime, we discover extended modes with highly fluctuating mode patterns and level repulsion behavior described by critical statistics, similar to the case of fractal systems. Finally, using electron beam lithography and high-resolution optical diffraction measurements, we fabricate a large-scale optical  Fourier quasicrystal structure and demonstrate experimentally its purely discrete diffraction spectrum with characteristic scaling of the scattering peaks, in excellent agreement with theoretical predictions. Our results establish optical Fourier quasicrystals as novel $k$-space engineered hyperuniform structures with far richer spectral and diffraction properties compared to periodic and quasiperiodic media, with applications to photonics and quantum devices.
\end{abstract}

\maketitle


\section{\label{sec:intro}Introduction}
Periodic photonic crystals and photonic quasicrystals enable precise control over optical transport and light-matter interactions through engineered diffraction and Fourier-space design in the optical domain. Conventional photonic crystals rely on translational periodicity to establish discrete, periodic reciprocal lattices, driving strong Bragg scattering that shapes optical dispersion and provides well-defined reciprocal lattice vectors for nonlinear quasi-phase-matching (QPM) \cite{joannopoulos2008molding,sakoda2005optical,arie2010periodic,lifshitz2005photonic,berger1998nonlinear}. Fundamentally, periodic structures, such as classical crystals, are characterized by atoms that repeat regularly in space. By the Poisson summation formula, the Fourier transform of a periodic lattice is also a periodic lattice and the diffraction spectrum is rigidly determined by translational symmetry \cite{senechal1996quasicrystals,Jan94,baake2013aperiodic}. 

Following Dan Shechtman’s 1982 discovery of quasicrystalline order via electron diffraction \cite{shechtman1984metallic}, photonic quasicrystals, such as Penrose-tiled architectures, replace translational periodicity with long-range rotational order \cite{senechal1996quasicrystals,baake2013aperiodic,janssen2018aperiodic,macia2020quasicrystals}. This aperiodic geometry yields a dense set of sharp Bragg peaks in Fourier space exhibiting crystallographically forbidden rotational symmetries (e.g., 5-, 8-, 10-, and 12-fold), enabling multi-directional diffraction, nearly isotropic photonic bandgaps, and simultaneous or broadband QPM across multiple nonlinear optical processes \cite{lifshitz2005photonic,arie2010periodic,florescu2009complete,steurer2007photonic,vardeny2013optics,bahabad2008engineering}.
Despite these advantages, both architectures face inherent reciprocal-space trade-offs that limit their performance in advanced diffractive and nonlinear applications. While periodic photonic crystals achieve high diffraction and conversion efficiencies from their sparse, discrete reciprocal lattices, they remain fundamentally constrained by crystallographic rotational symmetries and the limited number of reciprocal lattice vectors, restricting multi-directional operation and multi-wavelength QPM. 

Conversely, traditional quasicrystals such as the Penrose lattice overcome these symmetry limits with dense reciprocal-space spectra, but the resulting proliferation of closely spaced, low-intensity Bragg peaks dilutes the Fourier coefficients, reducing nonlinear conversion efficiencies and introducing parasitic scattering channels \cite{vardeny2013optics,david2001isotropic,lifshitz2005photonic,dal2012deterministic}. 
In fact, the diffraction measure of traditional quasicrystals is pure point (composed entirely of countable Dirac delta functions $\delta_k$), yet the support of these peaks is mathematically dense in $k$-space. Specifically, the peak positions form an additive group ($\mathbb{Z}$-module) and between any two bright Bragg peaks, there is an infinite number of smaller, dimmer peaks, creating a dense background of overlapping scattering points \cite{baake2013aperiodic,senechal1996quasicrystals,Jan94,janssen2018aperiodic}. Physical discreteness is maintained only because the integrated intensity in any finite region is finite and most peaks drop below experimental detection limits. 
Moreover, physical quasiperiodic structures, mathematically described by model sets or by Meyer sets, rely either on intrinsic geometric spacing constraints or on ``cut-and-project" construction methods, such as the slicing of a higher-dimensional periodic lattice at an irrational angle, forcing these structures to result in only a finite set of local configurations \cite{baake2013aperiodic,Jan94}.

Fourier quasicrystals (FQCs) bridge the divide between periodic crystals and traditional quasicrystals by directly engineering a finite, discrete set of high-amplitude spatial frequencies, with arbitrary rotational
symmetries in reciprocal space, combining the high efficiency of periodic lattices with the multi-directional and multi-wavelength versatility of aperiodic structures. 

A Fourier quasicrystal (FQC) is a mathematical object defined by an aperiodic, discrete set of points in space whose Fourier transform (or diffraction spectrum) is purely discrete \cite{lev2013measures,lev2016quasicrystals}.
More precisely, we call a nonempty, uniformly discrete point set
$\Lambda\subset\mathbb R^d$ an FQC if the
Fourier transform of its microscopic number density is a pure-point
measure with only finitely many Bragg peaks in every bounded region
of reciprocal space
\cite{lev2013measures,olevskii2020fourier,kurasov2020stable,alon2024gap,alon2025higher}.
For identical scatterers of unit weight, the density and its Fourier
transform, the array factor, are given by
\begin{align}
  \rho(\mathbf r)
    &= \sum_{\mathbf r_n\in\Lambda}
       \delta^{(d)}(\mathbf r-\mathbf r_n), \\
  \widehat{\rho}(\mathbf q)
    &= \sum_{\mathbf q_n\in S(\Lambda)}
       c_n\,\delta^{(d)}(\mathbf q-\mathbf q_n),
       \qquad c_n\ne 0.
\end{align}
Here $\mathbf r_n$ are the scatterer positions and $\mathbf q_n$ are
the Bragg peak locations. Each Bragg peak $\mathbf q_n$ is isolated, namely, it has a minimal distance from its
neighbors,
\begin{equation}
\epsilon_n=\min_{m\ne n}\|\mathbf q_n-\mathbf q_m\|>0.
\end{equation}
If $\Lambda$ is nonperiodic, then $\inf_n\epsilon_n=0$.
\cite{lev2013measures}.
This means $k$-space is completely empty between
spots, even considering infinite detector sensitivity.
As a result, FQCs feature a spectrum of isolated Bragg peaks that lacks the infinitely dense background noise plaguing
traditional quasicrystal models.
The gap in $k$-space around the forward peak $\mathbf q_0=0$ makes
the FQC array $\Lambda$ stealthy hyperuniform. It was also explicitly proved that the number variance is upper bounded by $\sigma_N^2(R)<CR^{d-1}$ for some constant $C>0$ \cite{alon2025higher}.

Unlike model sets or Meyer sets, FQCs can have an infinite variety of local configurations and arbitrary, non-repeating gap distributions between points. As proven by Pavel Kurasov and Peter Sarnak \cite{kurasov2020stable}, non-trivial FQCs can be generated from the zero sets of real-rooted trigonometric polynomials and Lee–Yang varieties, rather than higher-dimensional lattice projections. While both traditional and FQCs are ordered but non-periodic, they differ in how they are constructed, how structural constraints are applied, and their physical behavior \cite{kurasov2020stable,alon2025higher,campaniello2026wave}.
For example, model set quasicrystals obtained from cut-and-project schemes, such as Penrose tilings, possess Finite Local Complexity (FLC), which implies that within any given radius, there is only a finite number of distinct atomic clusters or bond lengths (i.e., there is a fixed set of local coordination geometries). 
In contrast, FQCs generally lack the FLC property.
An FQC can in fact exhibit an infinite continuum of different local neighborhoods, meaning that two distant regions of the structure may never share the exact same local atomic arrangement, potentially encoding much richer spectral properties. 
However, in order to fully display their distinctive spectral and structural properties without extrinsic finite-size effects, FQCs require a very large number of scattering centers precisely positioned in space, which makes their experimental demonstration particularly challenging. 
Recently, the hyperuniform behavior of a small-size FQC structure with $N=287$ scattering cylinders was experimentally demonstrated using water waves \cite{campaniello2026wave}. 

In this paper, we provide the first experimental demonstration of an optical FQCs structure with $N=10^{5}$ scattering centers that enable unambiguous characterization of their distinctive structural properties, and we theoretically investigate the scattering resonances and wave localization behavior in the optical domain for arrays with up to $N=6500$ electric dipoles, unlocking practical avenues for tailorable light transport and localization in highly diffractive linear and nonlinear photonic devices. 

Our paper is organized as follows: in Sec. \ref{structural}  we discuss the structural properties of FQCs and establish their hyperuniform nature. The spectral and localization properties of FQCs for TM dipole orientation, including pseudo-gaps formation, level statistics
and the spatial properties of the eigenmodes, are analyzed in Sec. \ref{spectral} via the Green’s matrix approach. The fabrication of photonic FQCs and the characterization of their optical diffraction properties are presented in Sec. \ref{experimental}. Finally, in Sec. \ref{conclusions} we draw our conclusions and discuss the implications of our work. In the Appendices, we further compare the optical properties of FQCs to those of triangular and Penrose systems, address finite-size scaling effects, and further detail our methodology.

\section{Structure and Hyperuniformity of Fourier Quasicrystals}
\label{structural}

We constructed five planar FQC arrays by intersecting a periodic
structure in five dimensions with a two-dimensional plane. The five
samples share the same periodic structure and differ in the choice
of the plane. We first describe how this construction determines the
Bragg peak locations, and then give the equations used to generate
the positions of the scatterers.

In the general construction of an FQC introduced in \cite{alon2025higher}, the physical space has dimension $d$ and
the auxiliary internal space has dimension $n$. Let $M$ be a closed
$n$-dimensional manifold in $\mathbb R^d\times\mathbb R^n$, periodic
with respect to a full-rank lattice $L$ and transverse to the physical
plane $\mathbb R^d\times\{0\}$. Each intersection with this plane
gives one scatterer, so the array is
\begin{equation}
  \Lambda=\{\mathbf r\in\mathbb R^d:(\mathbf r,0)\in M\}.
\end{equation}

To see where the Bragg peaks occur, we write each reciprocal-lattice
vector as $\mathbf G=(\mathbf q_{\mathbf G},\boldsymbol\xi_{\mathbf G})
\in\widehat L$, where $\mathbf q_{\mathbf G}$ is its projection onto
physical reciprocal space. Restricting to the physical plane takes
each Fourier mode of $M$ to the reciprocal vector
$\mathbf q_{\mathbf G}$. For a generic orientation of the lattice,
these projected frequencies are distinct and form a dense set. The
amplitude at each such frequency is determined by one period of $M$
\cite{alon2025higher},
\begin{equation}
  c_{\mathbf G}
  =\frac{1}{v_L}\int_{M/L}
    e^{- i(\mathbf q_{\mathbf G}\cdot\mathbf r+
                \boldsymbol\xi_{\mathbf G}\cdot\mathbf u)}
    \,d^n u ,
\end{equation}
where $v_L$ is the volume of a lattice cell and $d^n u$ is the
volume element obtained by projecting each local sheet of $M$ onto
the internal coordinates $\mathbf u$ in $\R^n$.

The coefficient $c_{\mathbf G}$ is the amplitude of the infinite
array factor at the projected wave vector $\mathbf q_{\mathbf G}$.
For the generic lattice orientation used here, distinct reciprocal-lattice
vectors have distinct projections. Thus each Bragg peak $\mathbf q_n$
comes from a unique vector $\mathbf G_n\in\widehat L$, and
\[
  \mathbf q_n=\mathbf q_{\mathbf G_n},
  \qquad c_n=c_{\mathbf G_n}.
\]
Only vectors $\mathbf G$ with $c_{\mathbf G}\ne 0$ contribute a Bragg peak.
A projected frequency is a Bragg peak precisely when
$c_{\mathbf G}\ne 0$. To construct an FQC one needs a manifold that satisfies a spectral condition:  the Fourier coefficients
have conical Fourier support. That is, there is a constant $C_M>0$
such that
\begin{equation}\label{eq: bound}
  c_{\mathbf G}\ne 0
  \quad\Longrightarrow\quad
  \|\mathbf G\|\le C_M\|\mathbf q_{\mathbf G}\|.
\end{equation}
Thus, the number of $\mathbf q_n$ Bragg peaks in a $k$-space ball of radius $Q$ is at most the number of reciprocal Lattice vector $\mathbf G\in\widehat{L}$ satisfying $\|\mathbf G\|<C_M Q$, which grows like $O(Q^{d+n})$. In particular there are
finitely many.

For the numerical construction, we use coordinates in which the
periodic structure stays fixed as the physical plane varies.
Choose an invertible  $n+ d$ times $n+ d$ matrix $A$ that maps $L$ onto
$\mathbb Z^{d+n}$. Then $M'=AM$ is $\mathbb Z^{d+n}$-periodic,
and the physical plane is parameterized by
$A(\mathbf r,0)=B\mathbf r$, where $B$ consists of the first $d$
columns of $A$. The intersection condition becomes
\begin{equation}
  \Lambda=\{\mathbf r\in\mathbb R^d:B\mathbf r\in M'\}.
\end{equation}
It is both a necessary and sufficient condition for every FQC that, in suitable lattice coordinates, $M'$ is obtained from the
torus part of a strict Lee--Yang variety and the matrix $B$ has all $d\times d$ minors positive and incommensurate \cite{alon2025higher,alonKummer2026characterization}.

For our five samples, $d=2$ and $n=3$ and we construct five different $5\times 2$ matrices, which we call $B^{(j)}$, each of which is constructed as in Eq.~\eqref{eq:fqc-frequency-normalization} to make sure its $2\times 2$ minors are positive and incommensurate. We use a single
three-dimensional strict Lee--Yang variety. We define it by the two
polynomial equations
\begin{align}
  0 &= (1+z_1)(1+z_2)(1+z_3)+2(1+z_1z_2z_3),
       \label{eq:poly2}\\
  0 &= (1+z_3)(1+z_4)(1+z_5)+(1+z_3z_4z_5).
       \label{eq:poly1}
\end{align}
Setting $z_\ell=e^{2\pi i t_\ell}$ in these equations gives the
common $\mathbb Z^5$-periodic manifold $M'$ in the five real
coordinates $(t_1,\ldots,t_5)$. In sample $j$, a scatterer is
placed at $\mathbf r=(x,y)$ whenever both equations hold with
\begin{equation}
  z_\ell=\exp\!\bigl(2\pi i(B^{(j)}\mathbf r)_\ell\bigr),
  \qquad \ell=1,\ldots,5.
\end{equation}
Thus each row of $B^{(j)}$ gives one of the five spatial frequencies
used to generate the planar pattern.

The frequency matrices $B^{j}$ are constructed as follows. For
$j=1,\ldots,5$, take $s_j=0,\,4/19,\,9/19,\,14/19,\,1$,
respectively, and set $t_j=1-s_j$.
The $C_{j}$ matrix used in this paper is:
\begin{equation*}\label{eq:Cj}
\begin{pmatrix}
t_j\sqrt{13}+s_j\sqrt{11} &
(t_j\sqrt{13}+s_j\sqrt{11})(t_j\sqrt{3/2}+s_j\sqrt{2}) \\
t_j\sqrt{11}+s_j\sqrt{7} &
(t_j\sqrt{11}+s_j\sqrt{7})(t_j\sqrt{7/3}+s_j\sqrt{3}) \\
t_j\sqrt{7}+s_j\sqrt{5} &
(t_j\sqrt{7}+s_j\sqrt{5})(t_j\sqrt{13/3}+s_j\sqrt{6}) \\
t_j\sqrt{5}+s_j\sqrt{3} &
(t_j\sqrt{5}+s_j\sqrt{3})(t_j\sqrt{29/3}+s_j\sqrt{11}) \\
t_j\sqrt{3}+s_j\sqrt{2} &
(t_j\sqrt{3}+s_j\sqrt{2})(t_j\sqrt{59/4}+s_j\sqrt{19})
\end{pmatrix}
\end{equation*}
For sample $j$, the frequency matrix $B^{(j)}$ is then
\begin{equation}
  B^{(j)}=\alpha_j C_j(C_j^{\mathsf T}C_j)^{-1/2}
  \label{eq:fqc-frequency-normalization}
\end{equation}
and it is normalized to have two orthogonal columns of equal length. Choose $\alpha_j>0$
so that the sum of its ten $2\times2$ minors equals one quarter
of the corresponding sum for $C_1$. Rows in each minor are taken
in increasing order. For each sample, the ten minors are positive
and linearly independent over $\mathbb Q$.

We used the algebraic structure of Eqs.~\eqref{eq:poly2}
and~\eqref{eq:poly1} to ensure that all solutions in $[-40,40]^2$
were found. Across the five samples, this gave 667,267 scatterer
positions. We obtained initial positions by polynomial homotopy
continuation, using integer exponents obtained by rounding
$40B^{(j)}$ entrywise. We then refined each position with the full
frequency matrix in Mathematica at machine precision, with
\texttt{AccuracyGoal} and \texttt{PrecisionGoal} both set to 12.
The maximal positional error was bounded by $10^{-12}$ in model
units. At the fabrication scale of 650~nm mean nearest-neighbor
spacing, this corresponds to less than $4\times10^{-18}$~m in the
nominal mask coordinates.

\begin{figure*}[t]
	\centering
	\includegraphics[width=\linewidth]{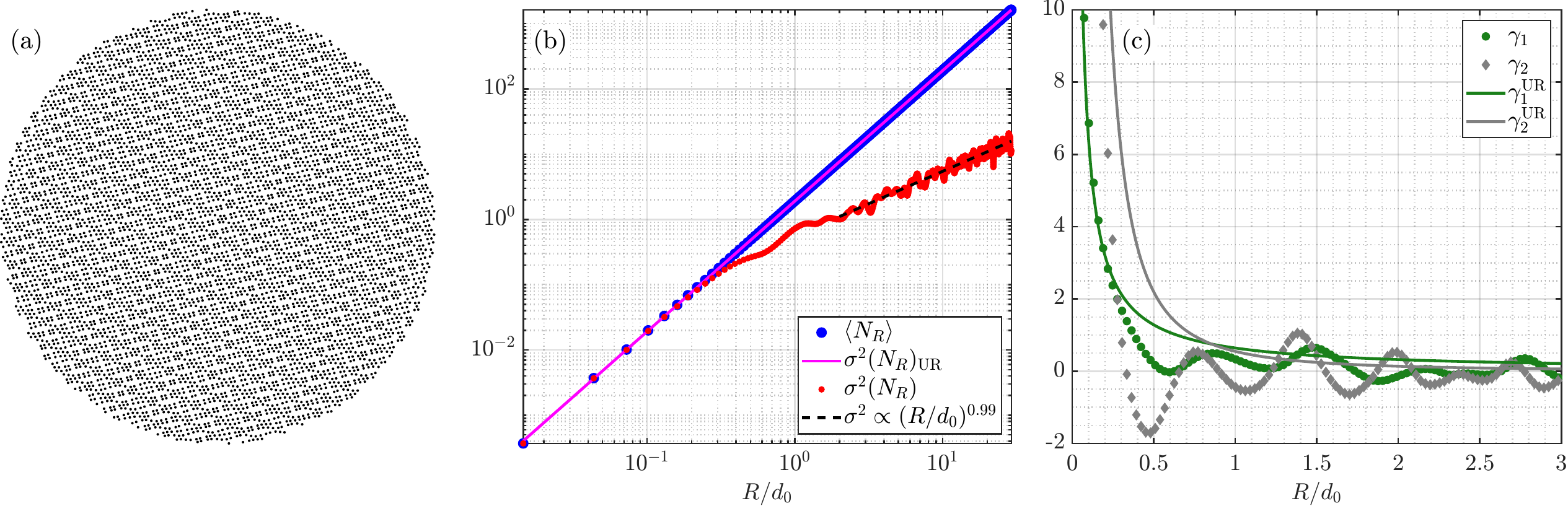}
	\caption{(a) $N=6500$ point scatterers spatially arranged in the investigated FQC geometry generated by the matrix $C_2$. (b) Double-logarithmic scaling of the local number variance $\sigma^{2}_{N}(R)$ for the FQC (red dots) and its asymptotic power-law fit $\sigma^{2}_{N}(R) \propto (R/d_0)^{0.99}$ (dashed black line), compared with the mean number of points $\langle N(R) \rangle$ inside the observation window (blue dots) and the theoretical volume-scaling number variance $\sigma^{2}_{N}(R)_{\mathrm{UR}} \propto R^{d}$ of an uncorrelated UR reference array (solid magenta line). (c) Comparison of the $\gamma_1$ and $\gamma_2$ functions of the FQC (green and gray dots) to the analytical trends of the uncorrelated Poisson processes (green and gray lines).}
	\label{fig:FQC_corr}
\end{figure*}

The structure shown in Fig. \ref{fig:FQC_corr}~(a) is obtained by
positioning one scattering electric dipole at each node of the
corresponding FQC point pattern, resulting in an aperiodic scattering array with a purely discrete and hyperuniform diffraction pattern. Hyperuniform structures are correlated
states of matter characterized by the suppression of long-wavelength
density fluctuations and have
been shown to play an important role in controlling light transport and localization
phenomena in both disordered and deterministic
systems \cite{Zh15a,To15,Man13a,Man13b,To16a,To16b,To18a,Go19,Sg20,Sg22,Ri25}.

More specifically, a hyperuniform system is one in which the local number variance $\sigma^{2}_{N}(R)\equiv\langle{N(R)^{2}}\rangle-\langle{N(R)}\rangle^{2}$ associated with a $d$-dimensional spherical window of radius $R$
grows more slowly than $R^{d}$, where $N(R)$ is the number of
points within the window and angular brackets denote an ensemble
average \cite{To03a,To18a}. In contrast, for statistically homogeneous point patterns
in $d$ dimensions, disordered non-hyperuniform systems have $\sigma^{2}_{N}(R)\sim R^{d}$.
A precise characterization of hyperuniformity of materials can equivalently be given in $k$-space based on the exponent $\alpha$ of the power-law scaling of their
structure factor $S(k)$ in the vicinity of the $k$-space origin, i.e.,
$S(k)\sim k^{\alpha}$ in the limit $k\rightarrow 0$.
Specifically, $\alpha>1$, $\alpha=1$, and $0<\alpha<1$ define, respectively, the strong (Class I), the
logarithmic (Class II), and the weak (Class III) hyperuniform
class. 
Moreover, for hyperuniform systems, the value of the positive exponent $\alpha$ 
determines three distinct large-$R$ scaling behaviors
of the number variance \cite{To18a,To16b}:
\[
 \sigma^{2}_{N}(R)\sim 
\begin{cases} 
	R^{d-1} &  \alpha >1 \,\,\, \text{(Class I)}\\
		R^{d-1}\log{R} & \alpha=1 \,\,\, \text{(Class II)} \\
R^{d-\alpha} & 0<\alpha<1 \,\,\, \text{(Class III)}
\end{cases}
\]

In order to precisely determine the hyperuniformity class of a large-size ($N=6500$ dipoles) FQC array, we consider in Fig. \ref{fig:FQC_corr} (b) the large-$R$ asymptotic scaling of the fluctuations of the number of points $N(R)$ contained within a spherical window of radius $R$, quantified by the growth of the variance $\sigma^{2}_{N}(R)$ with respect to $R$.
Our results demonstrate  that the variance scaling for the investigated FQC point pattern (red dots) grows slower than $R^{d}$ and is accurately fitted (dashed black line) by an asymptotic exponent $\alpha\approx 1$, establishing that our structure belongs to the strong hyperuniformity class (Class I).
In Fig.~\ref{fig:FQC_corr}~(b), we also plot the scaling of the mean number of points $\langle N(R) \rangle$ within the observation window (blue dots) together with the theoretical number variance of a uniformly random (UR) Poisson reference pattern, $\sigma^{2}_{N}(R)_{\mathrm{UR}} = \langle N(R) \rangle$ (solid magenta line). For the UR array, the number variance grows as the volume of the $d$-dimensional spherical window rather than its surface, i.e., $\sigma^{2}_{N}(R)_{\mathrm{UR}} \propto R^{d}$, confirming that the UR system is not hyperuniform.
We further confirm our findings in Fig. \ref{fig:FQC_corr}~(c) where we evaluate the scaling of  higher-order correlation functions originally developed to analyze correlations in the energy levels of nuclear spectra and recently applied to the study of hyperuniform systems \cite{Sg20,Sg21,Sg22}.
In particular, for both the FQC and UR point patterns we compute the skewness (i.e., $\gamma_{1}$) and excess kurtosis (i.e., $\gamma_{2}$) functions defined in terms of the moments: 
\begin{equation}
	\mu_{j}=\langle(n-\langle{n}\rangle)^{j}\rangle
\end{equation}
where $n$ is the number of elements in an interval of length
$L$ and $\langle\ldots\rangle$ represents an average taken over many such intervals
throughout the entire system. The quantities $\gamma_1$ and $\gamma_2$, respectively equal to $\mu_{3}\mu^{-3/2}_{2}$ and $\mu_{4}\mu^{-2}_{2}-3$, are sensitive to three-level ($\mu_{3}$) and four-level
($\mu_{4}$) structural correlations and provide a precise characterization of level repulsion and long-range
order \cite{mehta2004random}. 
In Fig.~\ref{fig:FQC_corr}~(c), we compare the size-scaling behavior of the
$\gamma_1$ and $\gamma_2$ functions of the FQC (green and gray dots, respectively) with
the analytical expressions (green and gray lines, respectively) corresponding to a
uniform random (UR) point pattern, which can be expressed
as $\gamma^{UR}_{1}=(R/d_{1})^{-1}/2\sqrt{\rho}$ and $\gamma^{UR}_{2}=(R/d_{1})^{-2}/3\rho$, where $\rho$ is the number density and $d_{1}$ the average interparticle distance \cite{mehta2004random,Sg20}. Our data show that the FQC array exhibits a range where $\gamma_2$
is negative and oscillatory, indicating the presence of strong
structural correlations with a repulsion behavior. In contrast, the reference UR system does not display negative correlations up
to fourth-order correlation functions. Therefore, by unveiling the prominent anti-clustering behavior, our scaling analysis demonstrates the strongly hyperuniform nature of the investigated
FQC structures.

\section{Spectral and Localization Properties}\label{spectral}
In this section we study the wave transport and spectral properties of finite-size  FQCs point patterns using the powerful Green's matrix spectral method. Specifically, we 
analyze the band gap formation and light localization behavior by computing the density of states (DOS) and spectral distribution of the scattering resonances of two-dimensional (2D) arrays of $N=6500$ electric dipoles for both out-of-plane (TM) and 
in-plane (TE) dipole orientation \cite{skipetrov2016finite,skipetrov2020finite,monsarrat2022pseudogap}. This approach enables qualitative  understanding of the multiple scattering
behavior of arbitrary planar arrays of electric dipoles through the spectral properties of the corresponding Green’s matrix \cite{dal2016structural,Sg20,Sg22,Sg21,skolnick2026structural}. In particular, the Green's matrix of open scattering systems is non-Hermitian and the real and imaginary parts of its complex eigenvalues $\Lambda_{m}$ ($m\in 1,2,\ldots,N$) correspond to the frequency detuning $(\omega_{m}-\omega_{0})$ and decay rate $\Gamma_{m}$ (both normalized to the resonant width $\Gamma_{0}$ of an isolated dipole) associated to the scattering resonances of the investigated system \cite{Rusek,Rusek2,Rusek3}. 

\begin{figure*}[t]
	\centering
	\includegraphics[width=\linewidth]{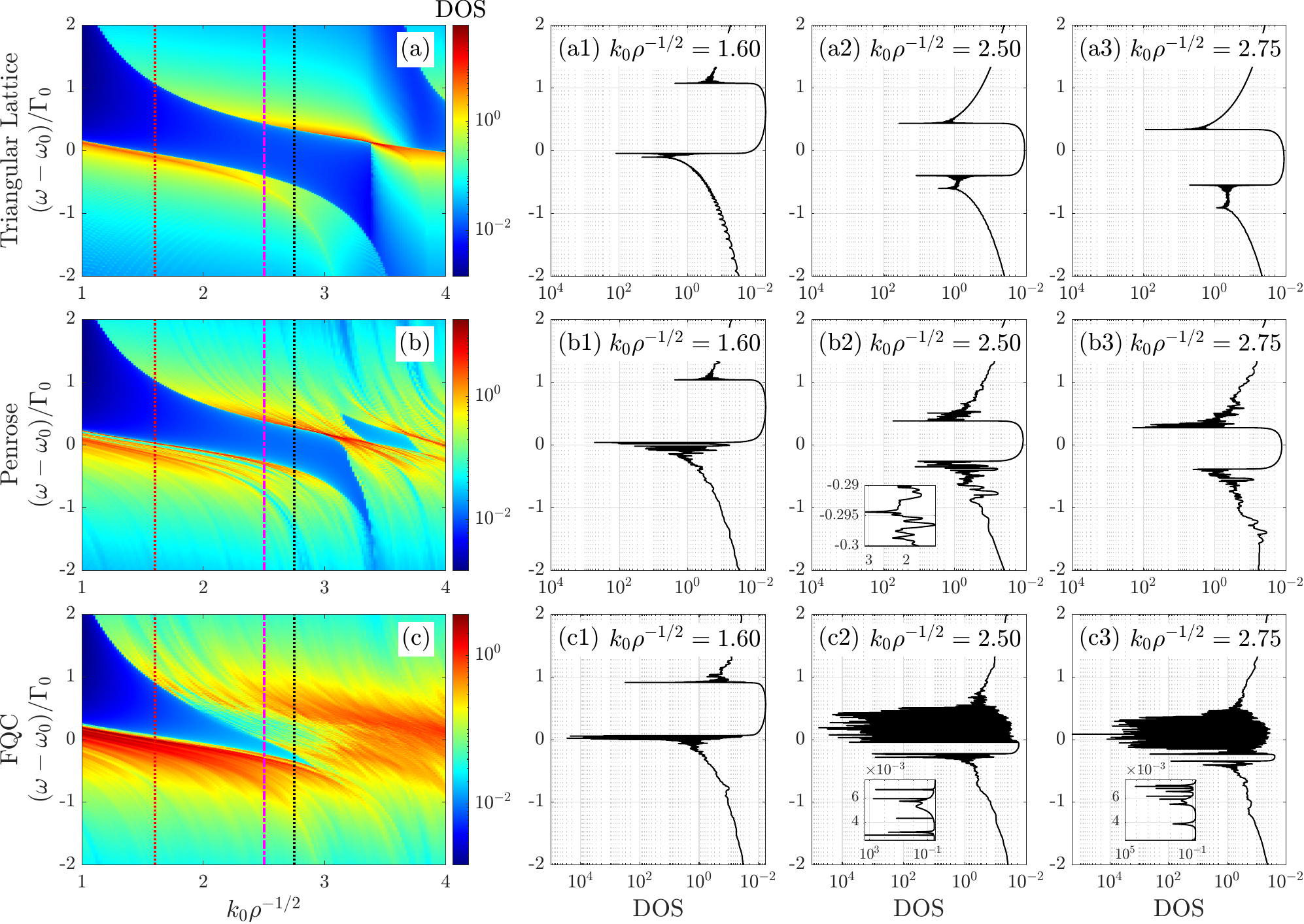}
	\caption{TM DOS maps for: (a) triangular lattice, (b) Penrose, and (c) Fourier quasicrystal. The maps are plotted as a function of the normalized wavenumber $k_{0}\rho^{-1/2}$ and the normalized angular frequency $(\omega - \omega_{0})/\Gamma_{0}$. Panels (a1)--(a3), (b1)--(b3), and (c1)--(c3) display corresponding line cuts extracted from the DOS maps at $k_0\rho^{-1/2} = 1.60$ (red dotted line), $2.50$ (magenta dashed-dotted line), and $2.75$ (black dotted line).
		Calculations are performed for arrays of $N=6500$ dipoles, with a normalized angular frequency resolution of $8\times 10^{-3}$ in the DOS maps and $10^{-7}$ in the line cuts.
	}
	\label{fig:TM_DOS_map}
\end{figure*}

This approach rigorously accounts for all the multiple scattering orders and the unambiguous determination of the DOS for both TM and TE scenarios. In addition, the optical response of finite-size arrays was also investigated in the Appendix by computing the local density of states (LDOS) obtained by solving the multiple scattering Foldy-Lax equations within the Green's matrix method under dipole excitation \cite{Sg19,Sg22,Da21,caze2013strong}. 
In this approximation, each scattering element is treated as a subwavelength resonant electric dipole, valid in the Rayleigh regime $k_0 a_{\rm sc}\ll 1$, where $a_{\rm sc}$ is the physical scatterer radius and $k_0$ is the free-space wavenumber \cite{Sg19,Sg22,Da21,Ca25,caze2013strong}. 
The material and size dependence of each scatterer is absorbed into its resonant Breit-Wigner polarizability, while the collective optical response is determined by the multiple electromagnetic coupling among the dipoles. 
To avoid artifacts induced by sharp geometrical corners in the arrays, we consider circular window cutouts of all the structures, e.g., see for instance Fig.~\ref{fig:FQC_corr}~(a).

This framework directly probes the scattering resonances of open arrays without imposing periodic boundary conditions, making it well suited to random media and aperiodic deterministic structures such as traditional quasicrystals and Fourier quasicrystals \cite{Sg19,Sg22,Ca25}. 
Furthermore, we note that for deterministic aperiodic arrays, Green matrix calculations have been shown to recover the spatial structure of localized band-edge modes previously obtained using full-wave finite-element LDOS simulations \cite{Li11,Sg19,Tr12}, supporting the reliability of the Green-matrix approach for diagnosing spectral depletion and localized resonances in finite, aperiodic, photonic structures. 
For TM polarization, we use the scalar Green matrix, while for TE polarization (shown in the Appendix) we use the corresponding dyadic Green matrix that fully accounts for near-field coupling effects \cite{monsarrat2022pseudogap,Sg19,Sg22}.
The complex eigenvalues of these non-Hermitian matrices encode the normalized detuned frequencies and decay rates of the scattering resonances, from which we compute the optical density of states $\mathcal{N}(\omega)$ \cite{skipetrov2020finite,Sg19,Sg22,monsarrat2022pseudogap,skolnick2026structural}.
In order to systematically investigate the band-gap
properties of the structures, we computed the phase diagrams
of the DOS as a function of frequency and normalized wave
numbers $k_{0}\rho^{-1}$ over a broad range of values. Here $k_{0}$ is the
free-space wave number \cite{monsarrat2022pseudogap,skolnick2026structural}. Note that the normalized
wavenumber is inversely related to the optical density $OD=\rho\lambda^{2}$ of the arrays according to $OD=4\pi^{2}/\gamma^{2}$ with $\gamma=k_{0}\rho^{-1/2}$.

Our results are summarized in Fig.~\ref{fig:TM_DOS_map} for TM polarization, while an equivalent study for TE polarization is displayed in Fig.~\ref{app_fig:TE_DOS_map} of the Appendix.
Moreover, in Fig.~\ref{app_fig:DOS_TM_N}~and~\ref{app_fig:DOS_TE_N}
we perform a size-scaling analysis of the DOS for arrays with increasing number of dipoles $N$, establishing that structures with $N=6500$ certainly do not suffer from finite-size effects. For this reason, all the results presented in the main text below refer to structures with this size. 
Specifically, in Figs. \ref{fig:TM_DOS_map} (a-c) we show the phase diagrams
of the DOS (TM polarization) for triangular, Penrose, and FQC point-dipole arrays, respectively. We notice that the triangular periodic
array exhibits a smooth and wide TM spectral gap (without any
localized states), whereas the Penrose and FQC arrays feature
progressively narrower and highly fragmented TM pseudogaps.  
High-resolution spectra across the detuned frequency at the three selected
normalized wavenumbers identified by the vertical dashed lines in Figs. \ref{fig:TM_DOS_map} (a-c) are displayed in Figs. \ref{fig:TM_DOS_map} (a1-c3) for all the investigated structures. The results show that the pseudogaps of Penrose and FQC arrays are populated by a large density of states near their extremely
fragmented (fractal) band edges and deep inside the depleted spectral
region, in stark contrast to the smooth TM spectral gap displayed by
the triangular array. Moreover, these pseudogaps open for the Penrose array at smaller values of the optical density (i.e., at larger normalized wavenumbers) compared to the FQCs shown in panels (c1-c3), which instead support sharply peaked localized states that are evident in the insets of Figs.~\ref{fig:TM_DOS_map}~(c2) and (c3). The DOS maps for the TE polarization, shown in Fig.~\ref{app_fig:TE_DOS_map}, establishes the robustness of the gap for the triangular array and a sizable gap narrowing for the Penrose array. Furthermore, in stark contrast with the TM case, for the FQC arrays there are no gap regions across all the investigated range of normalized wavenumbers. Instead, we observe a singular DOS spectrum dominated by localized states. Interestingly, it is known that no localization behavior can occur for uniform random arrays of dipoles under TE polarization \cite{skipetrov2014absence}, making FQCs structures particularity appealing for applications that require the engineering of localized resonant states. Finally, we remark that our conclusions equally apply across the five planar FQC arrays generated according to the five different $C_j$ matrices, as demonstrated by the DOS analysis shown in Fig.~\ref{app_fig:DOS_k} of the Appendix.

Because of the technological relevance of controlling vacuum fluctuations in complex optical nanostructures, we complement the spectral analysis of the DOS with the calculation of the finite-size scaling of the LDOS for both polarizations \cite{Li11,monsarrat2022pseudogap,Kl22,skolnick2026structural}, see Fig.~\ref{app_fig:LDOS}.
Specifically, in the Appendix we compute for all the arrays the Purcell factor $\rho({\bf r}_s,\omega)/\rho_0$, i.e., the LDOS at a source position ${\bf r}_s$ normalized by the corresponding homogeneous-medium value, which is enhanced by long-lived localized resonances inside depleted spectral regions \cite{Li11,Da21,monsarrat2022pseudogap,skolnick2026structural}. The results demonstrate that spectral gaps of the triangular and Penrose arrays are already well-formed for systems with $N=500$ dipoles while FQCs of the same size feature a singular LDOS with no spectral gaps, supporting our previous conclusions based on the DOS spectra.
Therefore, our combined global and local spectral analysis identifies localized optical resonances and distinguishes robust gaps from pseudogap behavior caused by finite residual DOS and localized in-gap resonances.

\begin{figure*}[t]
    \centering
    \includegraphics[width=\linewidth]{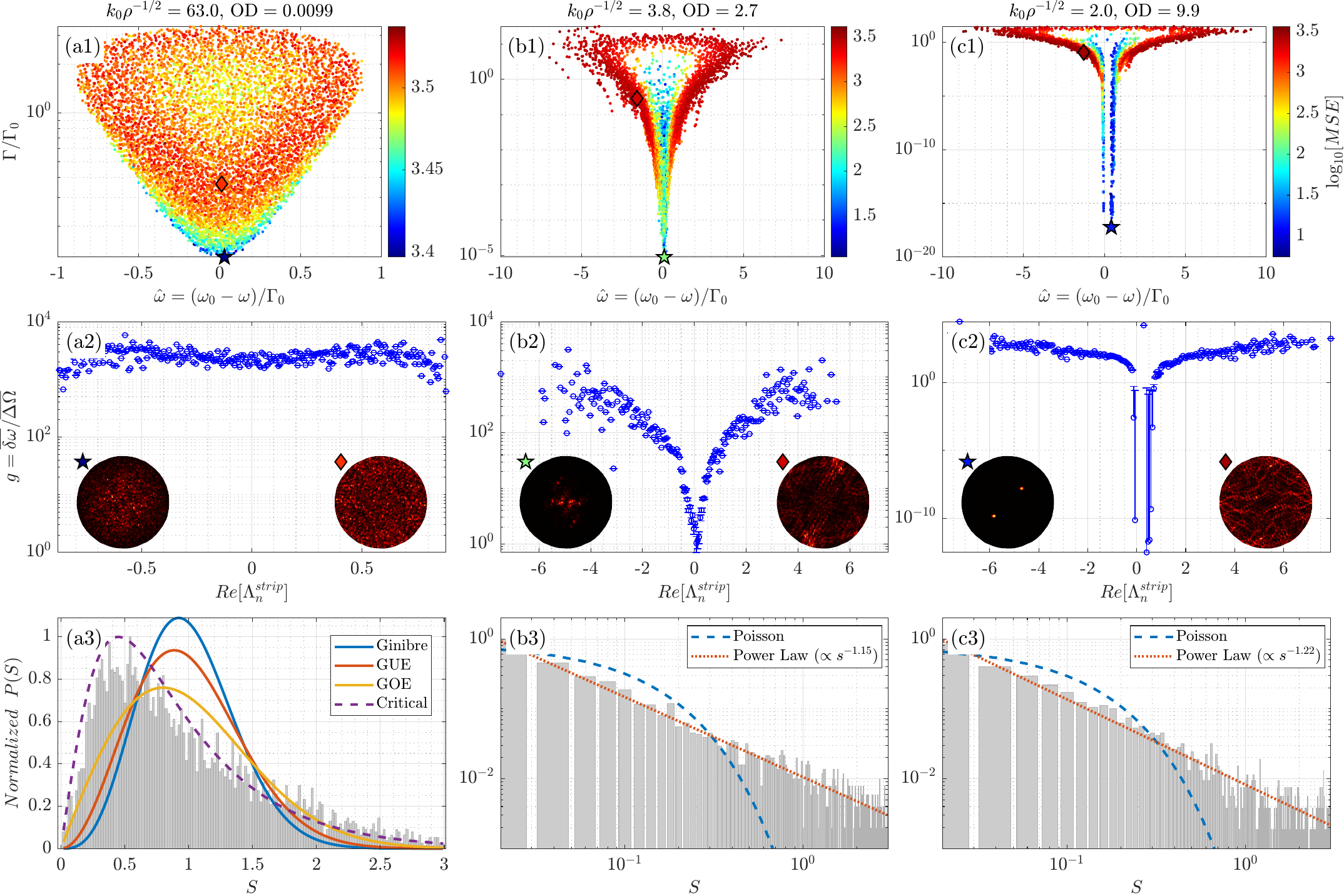}
    \caption{Spectral and transport analysis of the TM Green's matrix for the FQC dipole array ($N = 6500$) across three scattering regimes: low ($k_{0}\rho^{-1/2} = 63.0$, $\mathrm{OD} = 0.0099$), intermediate ($k_{0}\rho^{-1/2} = 3.8$, $\mathrm{OD} = 2.7$), and high ($k_{0}\rho^{-1/2} = 2.0$, $\mathrm{OD} = 9.9$) optical density. (a1), (b1), and (c1) Distributions of the complex eigenvalues in the $(\hat{\omega}, \Gamma/\Gamma_0)$ plane, color-coded by $\log_{10}|\mathrm{MSE}|$ of the corresponding eigenvectors. (a2), (b2), and (c2) Thouless conductance $g = \overline{\delta\omega}/\overline{\Delta\Omega}$ as a function of $\mathrm{Re}[\Lambda_n^{\mathrm{strip}}]$. The insets show the spatial profiles of two representative eigenmodes for each regime, whose spectral positions are indicated by the corresponding star and diamond markers in (a1)--(c1). (a3), (b3), and (c3) Normalized nearest-neighbor level-spacing distributions $P(S)$. In (a3), the numerical histogram is compared with the Ginibre (blue solid), GUE (red solid), and GOE (yellow solid) RMT ensembles, as well as with the critical statistics fit (dashed curve). In (b3) and (c3), shown on a log-log scale, the distributions are compared with Poisson statistics (blue dashed curves) and fitted by inverse power-law scalings $P(S) \propto S^{-\gamma}$ (red dotted lines) with $\gamma = 1.15$ and $\gamma = 1.22$, respectively.}
    \label{fig:TM_Eigen_Thouless_LevelSpacing}
\end{figure*}

In order to further investigate the spectral properties of the
FQC array, we analyze the distributions of complex eigenvalues of the Green's matrix, the Thouless conductance (or Thouless number), and the level-spacing statistics for different values of the scattering strength of the system quantified by the optical density $OD$ and the normalized wavenumber $k_{0}\rho^{-1/2}$. Fig. \ref{fig:TM_Eigen_Thouless_LevelSpacing} shows the results of this
analysis at three representative values of the optical density, as specified in the figure. In particular, Figs.~\ref{fig:TM_Eigen_Thouless_LevelSpacing}~(a1,b1,c1) display the distributions of complex eigenvalues for the TM Green’s matrix of an FQC in the small, intermediate, and large optical density regimes, respectively.
The complex eigenvalues are color-coded according to the $\log_{10}$ values of the modal spatial extent (MSE) of the corresponding eigenvectors, which is a parameter that quantifies the spatial extension of a given scattering resonance of the system \cite{Sg19,Sg20,Sg21,Sg22,skolnick2026structural}.
In the low optical density regime, the complex eigenvalue distribution does not show the presence of any long-lived scattering resonance with $\Gamma<<\Gamma_{0}$, as visible in Fig.~\ref{fig:TM_Eigen_Thouless_LevelSpacing}~(a1).
Consistently, the corresponding Thouless number $g>>1$ and the Green’s matrix eigenvectors are spatially delocalized across the array, as visible in Fig.~\ref{fig:TM_Eigen_Thouless_LevelSpacing}~(a2) where two representative eigenmodes are shown as identified by the corresponding symbols in Fig.~\ref{fig:TM_Eigen_Thouless_LevelSpacing}~(a1).
These resonances are labeled by the red rhombus and blue star markers that indicate their positions in the spectrum. In this regime, the Thouless number $g$ remains larger than unity independently of the frequency $\omega$, which indicates diffusive transport.
In contrast, by increasing the optical density spatially confined long-lived scattering resonances (i.e., with $\Gamma<<\Gamma_{0}$) appear in the spectrum when $\omega_{n}\approx\omega_{0}$, as clearly shown in Figs.~\ref{fig:TM_Eigen_Thouless_LevelSpacing}~(b1) and (c1).
Consistently, the Thouless number $g$ becomes much smaller than unity and the selected scattering resonances now correspond to strongly localized modes, as demonstrated in Fig.~\ref{fig:TM_Eigen_Thouless_LevelSpacing}~(c2).
In addition, the formation of spectral gap regions at large optical density reflects the long-range correlated nature of the analyzed FQC array in which we discovered a coexistence of localized and extended modes.

\begin{figure*}
    \centering
    \includegraphics[width=\linewidth]{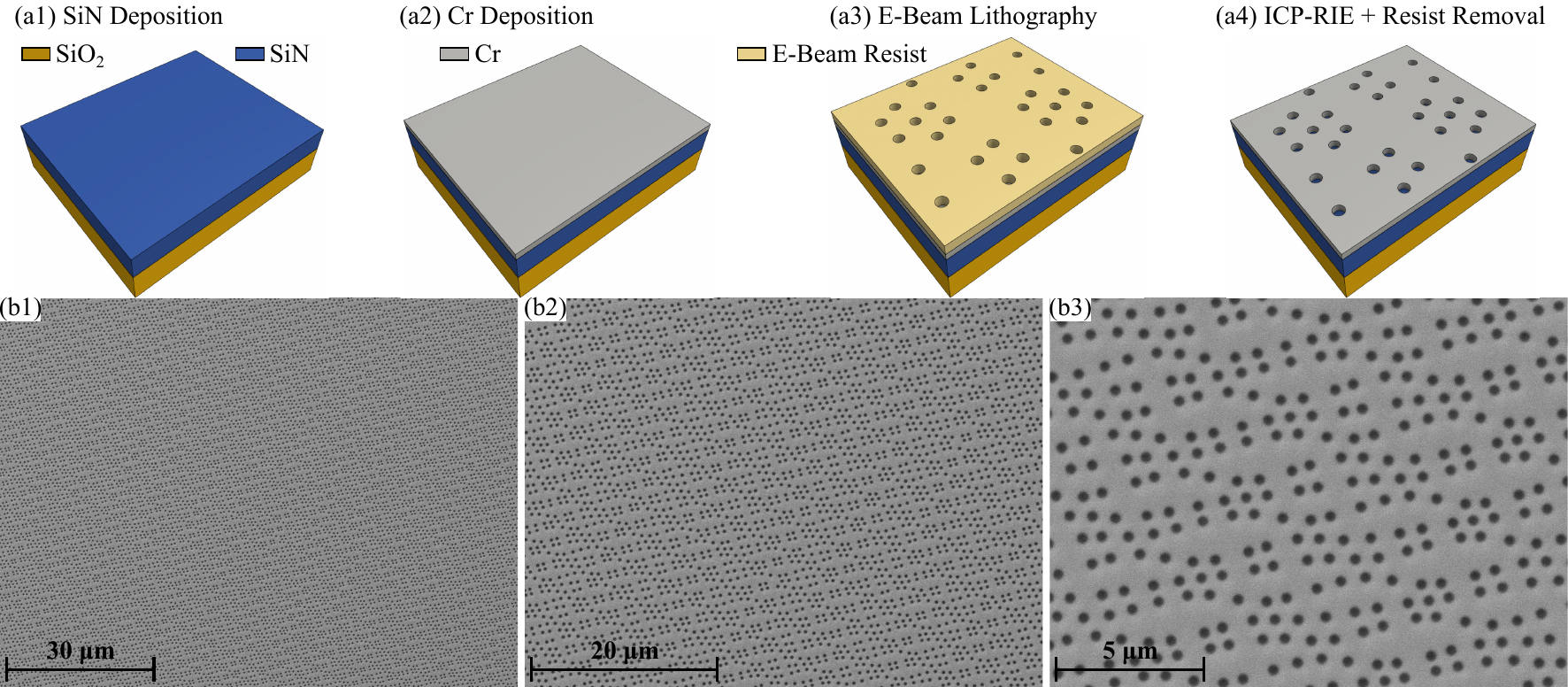}
    \caption{(a) Fabrication process flow used for the realization of the FQC structures. (b) SEM images at different magnifications of the Cr FQC structure composed by $N=10^5$ holes with a diameter of approximately $300\,{\rm nm}$ and a average center to center nearest-neighbor distance of $650\,{\rm nm}$.}
    \label{fig:SEM}
\end{figure*}

In both classical and quantum scattering theory, one of the most important diagnostics of an energy spectrum is its level spacing distribution, i.e., the statistical distribution of gaps between consecutive energy levels \cite{Stock}. Level
statistics provides important information about electromagnetic propagation in both closed and open
systems. In particular, the transition from diffusion to the localization regime in FQCs is confirmed by the switching from level repulsion to level clustering as a function of the scattering strength, shown in Figs.~\ref{fig:TM_Eigen_Thouless_LevelSpacing}~(a3,b3,c3), where $P(S)$ denotes the probability density
function of the normalized first-neighbor level-spacing distribution of
the complex eigenvalues of the Green’s matrix and $S$ is the nearest-neighbor eigenvalue spacing normalized to the average spacing \cite{escalante2018level,mondal2019optical,dal2016structural,wang2018spectral}. It is
well-established that the suppression of the level repulsion,
i.e., $P(S)\rightarrow 0$ when $S$ goes to zero, indicates the transition
into the localization regime for both scalar and vector
waves in two-dimensional and three-dimensional disordered
systems as well as for nonuniform deterministic aperiodic
structures \cite{Sg19,Sg20,Sg21,Sg22,Da16,Da21,Da19}. The level spacing distributions of closed (Hermitian) uniformly random systems is well explained using the canonical ensembles of random matrix theory (RMT), principally using the Gaussian Unitary Ensemble (GUE) and the Gaussian Orthogonal Ensemble (GOE). Indeed, from RMT it is possible to identify the presence of localized and extended states by
investigating level statistics in closed systems \cite{mehta2004random,guhr1998random}.
Moreover, the concept of eigenvalue
repulsion can be generalized to (non-Hermitian) open and uniformly random systems using the Ginibre's RMT ensemble \cite{haake1991quantum,ginibre1965statistical}. However,  the level statistics of open systems that are not uniformly random, such as correlated aperiodic structures, is presently not very well
understood, especially at low optical densities. 
In our study, we found that the distribution of level spacing predicted
by the Ginibre's ensemble (blue line) indeed does not describe the behavior of FQCs at the lowest optical density, as shown in Fig. \ref{fig:TM_Eigen_Thouless_LevelSpacing} (a3). For reference, we also plotted the predicted level spacing statistics from the GUE (red line) and GOE (yellow line) models, which also do not correctly describe the level spacing of the FQC array. In contrast, we found that a good fit to the level statistics of FQCs can
be obtained using the derivative of interpolation function,
called critical cumulative probability, proposed in Refs. \cite{zharekeshev1997asymptotics}:
\begin{equation}
	I(S)=\exp\left[\mu-\sqrt{\mu^{2}+(A_{c}S)^{2}}\right]
\end{equation} 
where $I(S)$ is the cumulative level spacing distribution function, and
$\mu$ and $A_{c}$ are fitting parameters.
The fit of our data using
this model is shown by the dashed black lines in Fig. \ref{fig:TM_Eigen_Thouless_LevelSpacing} (a3). The
critical statistics model used here has been originally introduced to account for the level spacing at the Anderson transition in random media \cite{zharekeshev1997asymptotics},
where the wave functions feature multifractal scaling, and it
has been proposed as a third universal level statistics valid at
the metal insulator transition (MIT) of aperiodic media.
On the other hand, at larger scattering strength (i.e., optical density) the data displayed in Figs. \ref{fig:TM_Eigen_Thouless_LevelSpacing} (b3) and (c3) demonstrate a clear suppression of level repulsion due to the presence of localized states. In this regime, two spatially separated,
exponentially localized states hardly influence each other, so
that distinct modes with infinitely close energies are possible.
For closed and uniformly random systems, this transition is typically characterized by RMT using a level spacing
distribution with a Poisson statistics.
\begin{figure*}
    \centering
    \includegraphics[width=\linewidth]{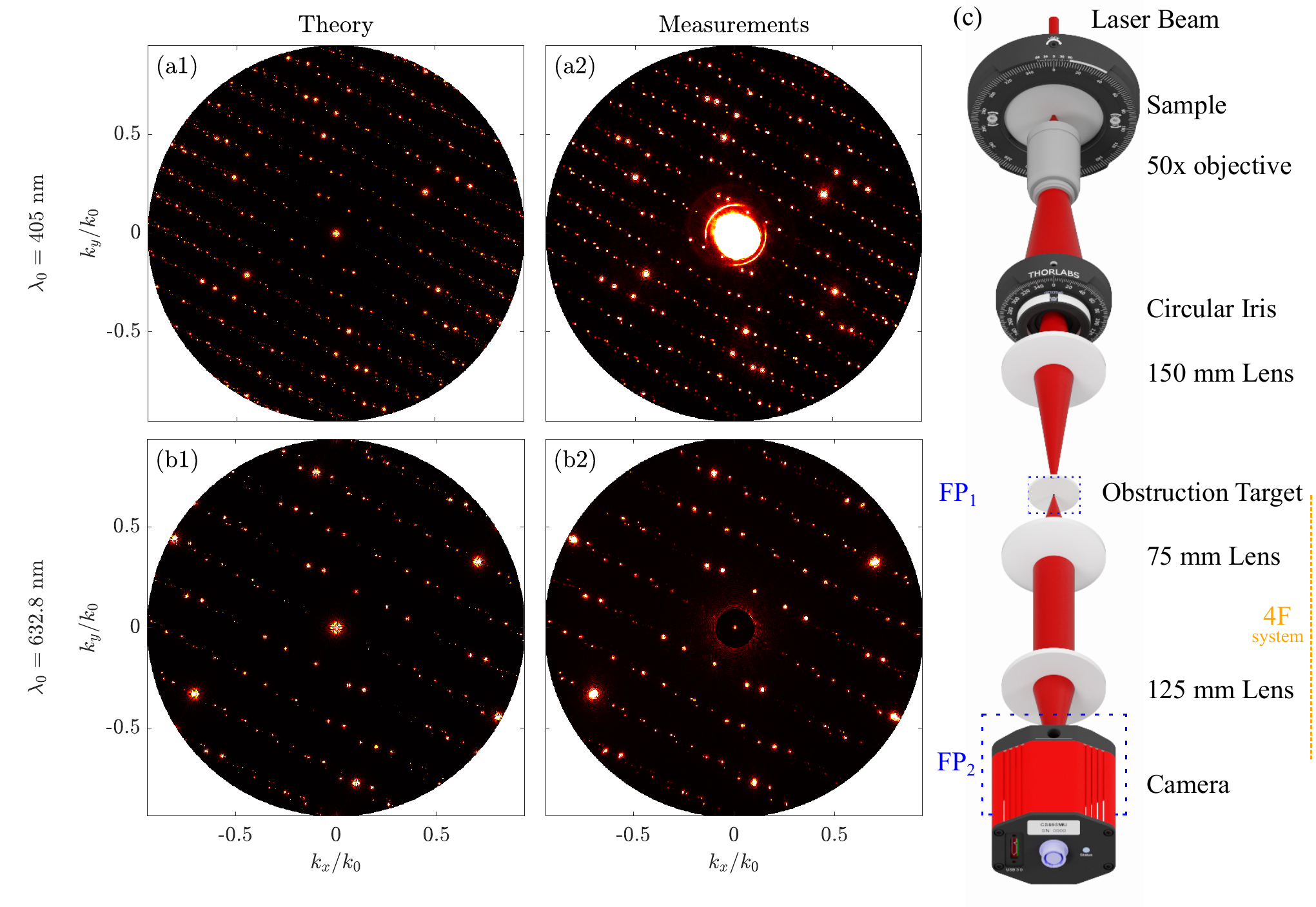}
    \caption{Theoretical and experimental structure factor of the FQC and optical characterization setup. (a1), (b1) Numerically calculated and (a2), (b2) experimentally measured structure factors at excitation wavelengths of $\lambda_0 = 405\,\mathrm{nm}$ and $\lambda_0 = 632.8\,\mathrm{nm}$, respectively. In (a2), the pattern is recorded directly at the first Fourier plane ($\mathrm{FP}_1$), whereas in (b2) the central DC component is suppressed using a $500\,\mu\mathrm{m}$ circular obstruction target placed at $\mathrm{FP}_1$ and imaged onto the second Fourier plane ($\mathrm{FP}_2$). (c) Schematic of the optical setup employed for the Fourier-space measurements, illustrating the $50\times$ high-NA objective ($\mathrm{NA} = 0.95$), spatial filtering iris, $150\,\mathrm{mm}$ Fourier lens, and $4f$ relay system ($75\,\mathrm{mm}$ and $125\,\mathrm{mm}$ lenses).}
    \label{fig:Th_Exp_SF}
\end{figure*}
On the contrary, as visible in Figs. \ref{fig:TM_Eigen_Thouless_LevelSpacing} (b3) and (c3), the level-spacing distributions of the FQC array are well reproduced by the inverse power-law
scaling $P(S)\sim s^{-\gamma}$ with values of the exponent $\gamma$ equal to $1.15$ and $1.22$, respectively. Level clustering with power-law scaling indicates anomalous
transport within a strong subdiffusive regime in which the width
of a wave packet $\sigma^{2}$ increases in time with power-law scaling
$t^{2\nu}$ and $\nu\in [0,1]$ \cite{Sg20,cvitanovic2013quantum,geisel1991new,sebbah1993anomalous}. 
The anomalous exponent $\nu$ is related
to the parameter $\gamma$ through the relation $\nu=(\gamma-1)/d$, where
$d$ is the system dimensionality \cite{cvitanovic2013quantum,geisel1991new,sebbah1993anomalous}.
By substituting the
$\gamma$ values extrapolated by using a least-square method, we
find that the exponent $\nu$ is
lower than $0.5$, showing that the propagation of wave packets
throughout the investigated FQC structures is subdiffusive. 
This finding indicates that the subdiffusive propagation of wave packets through FQC structures reflects
a significant wave interference correction to classical
diffusion due to the onset of weak localization \cite{john1991localizaton}.


\section{Experimental demonstration of FQC structural properties}\label{experimental}

To experimentally demonstrate the distinctive geometrical properties of FQCs, captured by their extremely complex structure factor, we fabricated and analyzed the pattern realized in a device structure consisting of a 385\,nm-thick silicon nitride (SiN) layer topped with a 25\,nm-thick chromium (Cr) layer on a silica ($\mathrm{SiO_2}$) substrate. The SiN layer was deposited via inductively coupled plasma chemical vapor deposition (ICPCVD), whereas the Cr layer was grown by electron-beam evaporation.
To measure the structure factor of the FQC, the pattern was defined in the Cr layer using circular holes with a radius of 150\,nm and an average nearest-neighbor distance of 650\,nm.
These geometrical parameters were chosen to achieve an optimal structure factor when the structure is excited by a 405\,nm or 632.8\,nm laser.

Following the fabrication process flow illustrated in Fig.~\ref{fig:SEM}~(a1)--(a4), after depositing the SiN and Cr layers onto the $\mathrm{SiO_2}$ substrate [Fig.~\ref{fig:SEM}~(a1)--(a2)], the sample was spin-coated with ZEP520A electron-beam resist at 4000\,rpm, yielding a film thickness of approximately 400\,nm. Next, using a 50\,keV electron-beam lithography system, the optimized pattern was exposed into the resist with proximity effect correction implemented via BEAMER, followed by development in $n$-amyl acetate [Fig.~\ref{fig:SEM}~(a3)]. The resulting pattern comprises $10^5$ holes distributed over a circular region approximately $300\,\mu\mathrm{m}$ in diameter.
Subsequently, the holes were transferred into the Cr layer by inductively coupled plasma reactive ion etching (ICP-RIE) in a $\mathrm{Cl_2}$/$\mathrm{O_2}$ gas mixture. The residual resist was then stripped using Remover 1165, followed by rinsing in isopropanol and deionized water [Fig.~\ref{fig:SEM}~(a4)].
\begin{figure}
    \centering
    \includegraphics[width=\linewidth]{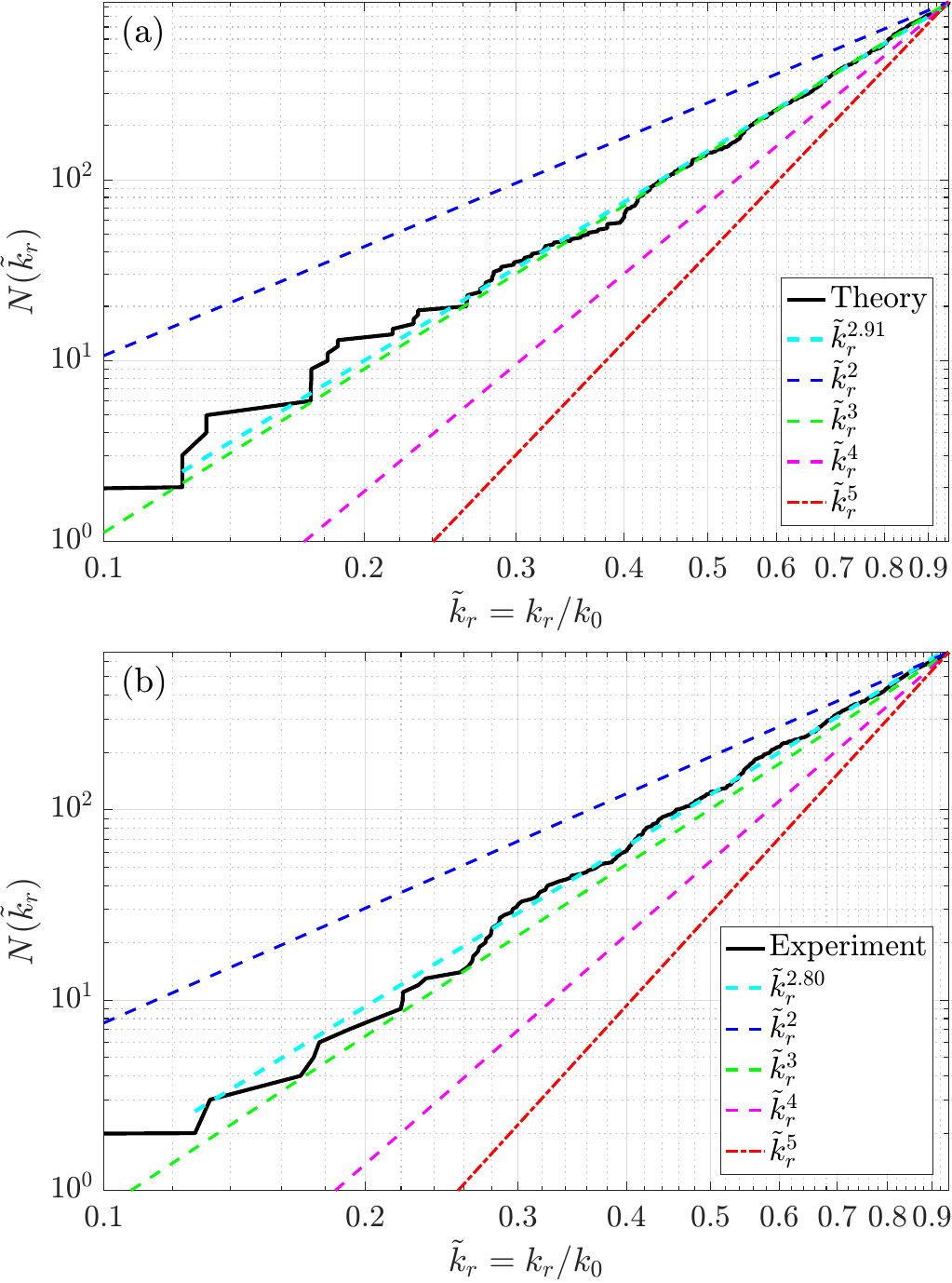}
    \caption{Theoretical and experimental scaling of the number of diffraction peaks in the structure factor as a function of the normalized radial wave vector $\tilde{k}_r$. Specifically, we consider the FQC generated using the matrix $C_2$ and excited at $\lambda=405\,{\rm nm}$.
    In both panels, the cyan dashed lines indicate power-law fits ($N(\tilde{k}_r) \propto \tilde{k}_r^\beta$) in log-log scale, yielding exponents of $\beta = 2.91$ (theory) and $\beta = 2.80$ (experiment). The remaining dashed and dash-dotted lines show reference power-law scalings $\tilde{k}_r^2$, $\tilde{k}_r^3$, $\tilde{k}_r^4$, and $\tilde{k}_r^5$ for comparison.}
    \label{fig:Th_Exp_SF_Growth}
\end{figure}
Figures~\ref{fig:SEM}~(b1)--(b3) show scanning electron microscope (SEM) images of the patterned Cr layer at different magnifications of the FQC structure generated using the matrix $C_2$, confirming the high positional accuracy and diameter uniformity of the holes. Notably, no non-circular holes or overlapping holes are observed, despite the significant variation in local hole density across different regions.

The structure factor of the FQC was experimentally measured at two excitation wavelengths, $\lambda_0 = 405\,\mathrm{nm}$ and $\lambda_0 = 632.8\,\mathrm{nm}$, using the optical setup illustrated in Fig.~\ref{fig:Th_Exp_SF}~(c).
The incident laser beam was resized and collimated to approximate plane-wave illumination of the patterned structure through the substrate. The light transmitted through the sample was collected by a $50\times$ high-numerical-aperture microscope objective ($\mathrm{NA} = 0.95$) and spatially filtered using a circular iris to isolate the region corresponding to the FQC pattern. A $150\,\mathrm{mm}$ focal-length lens was then used to form the first Fourier plane ($\mathrm{FP}_1$), where the structure factor can already be directly observed, as shown in Fig.~\ref{fig:Th_Exp_SF}~(a2) for $\lambda_0 = 405\,\mathrm{nm}$.
To suppress the intense central DC component in Fourier space, a $500\,\mu\mathrm{m}$ circular obstruction target was placed at $\mathrm{FP}_1$, followed by a $4f$ relay system consisting of a $75\,\mathrm{mm}$ and a $125\,\mathrm{mm}$ lens. This configuration re-images the structure factor onto a second Fourier plane ($\mathrm{FP}_2$), where a camera captures the diffraction pattern with the DC component removed. This second configuration was employed to obtain a cleaner measurement of the structure factor at $\lambda_0 = 632.8\,\mathrm{nm}$, as shown in Fig.~\ref{fig:Th_Exp_SF}(b2).

Panels (a1) and (b1) of Fig.~\ref{fig:Th_Exp_SF} display the theoretically calculated structure factors for the representative FQC generated using the matrix $C_2$ at $\lambda_0 = 405\,\mathrm{nm}$ and $\lambda_0 = 632.8\,\mathrm{nm}$, respectively, while panels (a2) and (b2) show the corresponding experimental measurements. Excellent agreement is observed between the experimental data and the theoretical predictions, with the same spatial distribution of diffraction peaks reproduced in both position and relative intensity. The slightly higher background noise observed in the measurements originates from residual scattering of the DC component and from diffraction/reflection artifacts at the camera sensor pixels surrounding the most intense peaks.

Figures~\ref{fig:Th_Exp_SF_Growth}(a) and \ref{fig:Th_Exp_SF_Growth}(b) show the scaling of the cumulative number of diffraction peaks $N(\tilde{k}_r)$ as a function of the normalized radial wave vector $\tilde{k}_r = k_r/k_0$ for the theoretical and experimental structure factors, respectively, of the representative FQC generated using the matrix $C_2$ an excited at $\lambda=405\,{\rm nm}$.
From the Poisson summation, $N(\tilde{k}_r)\sim \|\tilde{k}_r\|^d$ for any finite union of lattices, where $d$ is the physical dimension \cite{edwin2025gauss}.
In contrast, for a traditional model-set quasicrystal (e.g., a Penrose tiling), this counting problem is ill-defined without an intensity cutoff; however, once a finite intensity threshold is imposed, it likewise follows $N(\tilde{k}_r)\sim \|\tilde{k}_r\|^d$.
These conventional cases are fundamentally distinct from non-periodic FQCs, which exhibit anomalous power-law scaling $N(\tilde{k}_r)\sim\|\tilde{k}_r\|^\beta$ with $d<\beta\le n+d$~\cite{alon2025higher,edwin2025gauss}, where the upper bound comes from Eq.~\eqref{eq: bound} and provides an experimentally accessible bound on the ambient dimension $n$.
Power-law fits to the log-log data (cyan dashed lines in Fig.~\ref{fig:Th_Exp_SF_Growth}) yield scaling exponents of $\beta = 2.91$ for the theoretical structure factor and $\beta = 2.80$ for the experimental measurement.
Both values are substantially greater than the physical dimension $d = 2$, as also visually underscored by the comparison with the $\tilde{k}_r^2$ reference line, and are mutually compatible, showing close quantitative agreement.
The slightly lower slope observed in the experiment is likely attributable to finite experimental sensitivity and background noise, which prevent resolving the weakest, low-intensity diffraction peaks.
Nevertheless, our experiment unambiguously demonstrates the distinctive geometric nature of FQCs by retrieving an anomalous scaling exponent $\beta > d = 2$ in a physical sample for the first time. 

In summary, through nanofabrication and high-resolution optical diffraction measurements, we experimentally demonstrated for the first time the distinctive nature of the structure factor of FQCs, which is characterized by sharp, discrete peaks without a diffuse background and by a power-law scaling that exceeds the Euclidean dimensionality of the embedding space. Furthermore, our diffraction measurements confirm two defining features of the FQC reciprocal space: (i) the density of diffraction peaks increases with radial distance from the origin, and (ii) the intensity distribution of the diffraction peaks is non-monotonic, meaning that the innermost peaks are not necessarily the most intense.

\section{Conclusions}\label{conclusions}

We investigate the structural, scattering, transport, and wave localization properties of FQC arrays with up to $N=6500$ electric dipoles using the vectorial Green's matrix method for transverse magnetic and transverse electric polarization.
We first stablish the hyperuniform nature of FQCs using variance scaling and high-order correlation analysis indicating the presence of strong hyperuniformity (Class I) and structural correlations with repulsion behavior.
Then, by systematically comparing against benchmark periodic (triangular) and quasiperiodic (Penrose) structures, we demonstrate several distinctive features of FQCs scattering arrays.
Specifically, in the strong scattering regime we show the co-existence of pseudo-gaps and localized modes with power-law statistics of the complex level spacing and we discover the presence of critically extended modes with level repulsion behavior in the low scattering regime.
Furthermore, a comprehensive analysis of size-effects in the DOS and LDOS of FQCs is also provided in our extensive Appendices.
Finally, using electron beam lithography and high-resolution optical diffraction measurements, we provide the first experimental demonstration of a strongly diffractive FQC structure in the optical regime with up to $N=10^{5}$ scattering centers.
Our fabricated structure enabled the unambiguous determination of the distinctive FQC aperiodic order through the experimental analysis of the scaling behavior of diffraction peaks, described by a scaling exponent $\beta=2.80$ that is substantially greater than the Euclidean dimension ($d=2$) of the embedding space, in excellent agreement with theoretical predictions.
Our results establish optical FQCs as novel $k$-space engineered hyperuniform structures, yet fully deterministic, with far richer spectral and diffraction properties compared to both periodic systems and traditional quasicrystals. Based on this work, we envision that the unique structural and spectral properties of FQCs could provide novel opportunities for highly diffractive systems in linear and nonlinear photonics, enhanced light-matter coupling driven by a broad spectrum of localized states, novel quantum materials and devices.

\begin{acknowledgments}
This work was partially performed using the Optoelectronic Processing Facility (OPF) supported by the Boston University Photonics Center and at the Harvard University Center for Nanoscale Systems (CNS); a member of the National Nanotechnology Coordinated Infrastructure Network (NNCI), which is supported by the National Science Foundation under NSF award no. ECCS-2025158.
R.F. and L.D.N. are pleased to acknowledge that the computational work was performed on the Shared Computing Cluster, which is administered by Boston University’s Research Computing Services.
L.A. was partly supported by the Simons Foundation through the Collaboration on Localization of Waves (Grant No.~1027116, D.J.).
We are grateful to the Simons Foundation for hosting the Annual Meeting of the Simons Collaboration on Localization of Waves in New York City in February 2026, where L.A. and L.D.N. conceived and initiated this work.
\end{acknowledgments}

\appendix

\section{TE Density of States, Finite-Size Scaling, and Structural Robustness}
\label{app:DOS}

\begin{figure*}[t]
	\centering
	\includegraphics[width=\linewidth]{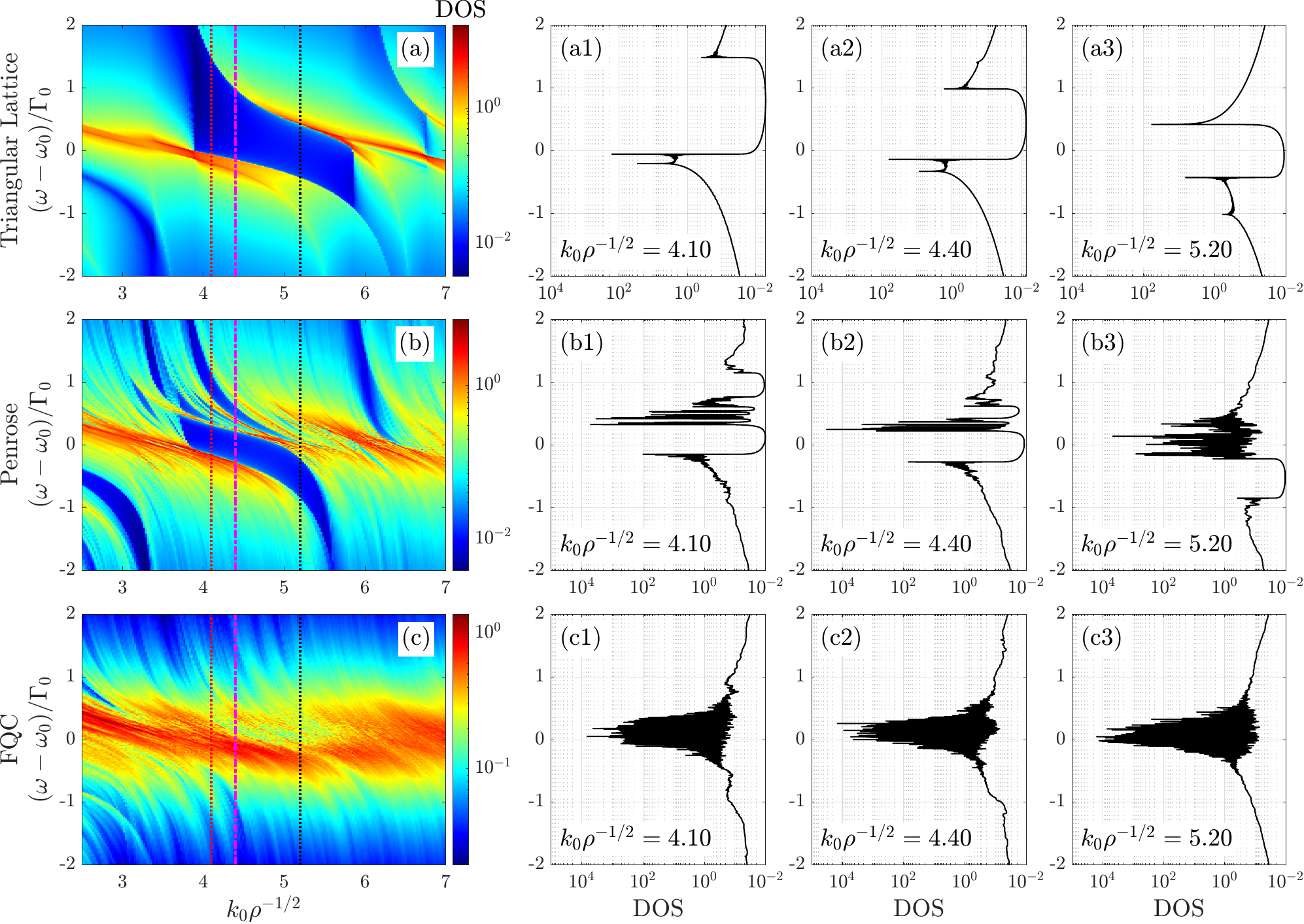}
	\caption{TE DOS maps for: (a) triangular lattice, (b) Penrose, and (c) Fourier quasicrystal. The maps are plotted as a function of the normalized wavenumber $k_{0}\rho^{-1/2}$ and the normalized angular frequency $(\omega - \omega_{0})/\Gamma_{0}$. Panels (a1)--(a3), (b1)--(b3), and (c1)--(c3) display corresponding line cuts extracted from the DOS maps at $k_0\rho^{-1/2} = 4.10$ (red dotted line), $4.40$ (magenta dash-dotted line), and $5.20$ (black dotted line). Calculations are performed for arrays of $N=6500$ dipoles, with a normalized angular frequency resolution of $8\times 10^{-3}$ in the DOS maps and $10^{-7}$ in the line cuts.}
	\label{app_fig:TE_DOS_map}
\end{figure*}

To complement the TM DOS analysis presented in the main text (Fig.~\ref{fig:TM_DOS_map}), Fig.~\ref{app_fig:TE_DOS_map} reports the TE DOS maps and representative spectral line cuts for the triangular lattice, Penrose quasicrystal, and Fourier quasicrystal (FQC) arrays with $N = 6500$ dipoles.
Consistent with the TM polarization case, both the triangular lattice [Fig.~\ref{app_fig:TE_DOS_map}~(a)] and the Penrose quasicrystal [Fig.~\ref{app_fig:TE_DOS_map}~(b)] support well-defined photonic band gaps; however, for TE polarization these gaps open at larger values of the normalized wavenumber $k_0\rho^{-1/2}$ compared to the TM regime (Fig.~\ref{fig:TM_DOS_map}).
In stark contrast, the FQC array [Fig.~\ref{app_fig:TE_DOS_map}~(c)] does not exhibit a TE band gap across the investigated parameter range.
Instead, the line cuts at $k_0\rho^{-1/2} = 4.10$, $4.40$, and $5.20$ [Figs.~\ref{app_fig:TE_DOS_map}~(c1)--(c3)] reveal a dense continuum of closely spaced resonant peaks centered around $(\omega - \omega_0)/\Gamma_0 \approx 0$.

\begin{figure*}[t]
	\centering
	\includegraphics[width=\linewidth]{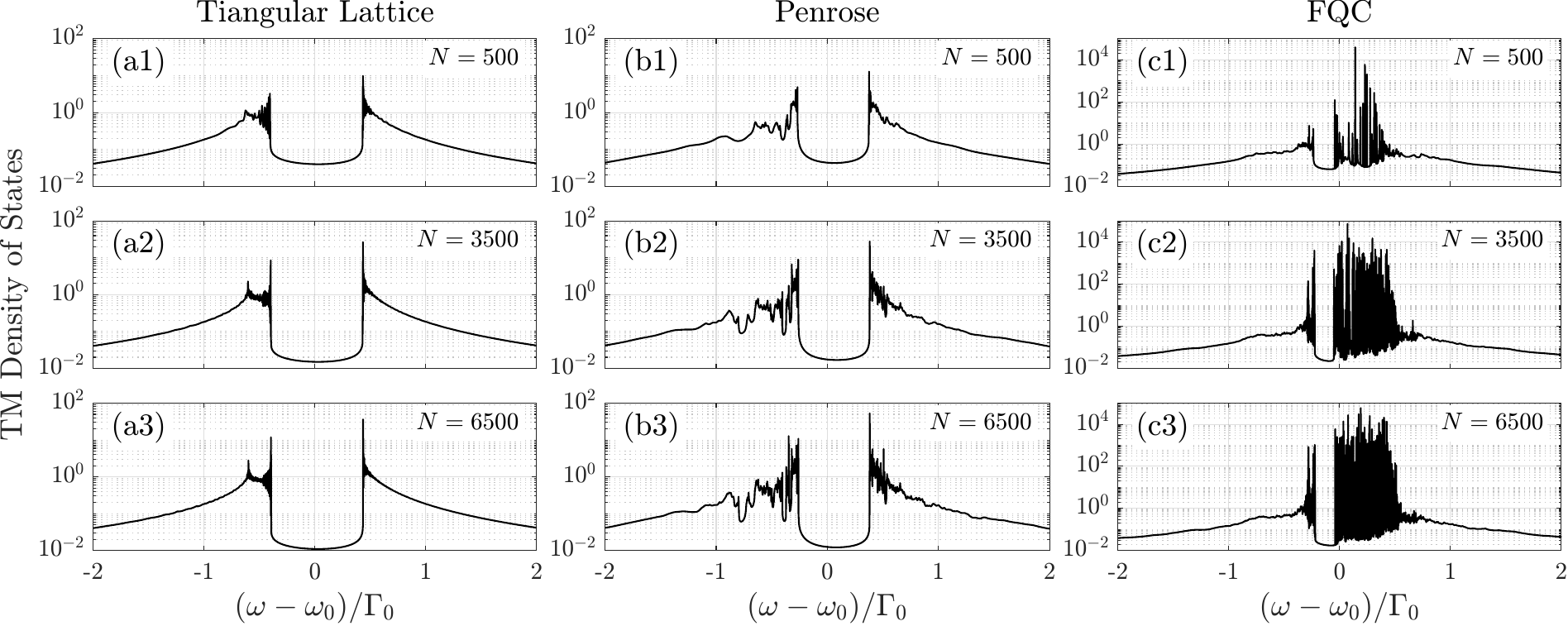}
	\caption{TM DOS as a function of the normalized angular frequency $(\omega-\omega_0)/\Gamma_0$ for different numbers of dipoles $N$. Panels (a1)--(a3), (b1)--(b3), and (c1)--(c3) show the TM DOS for the triangular lattice, Penrose, and FQC structures, respectively, evaluated at $N = 500$, $3500$, and $6500$. The resolution in $(\omega-\omega_0)/\Gamma_0$ is $10^{-7}$, and the normalized wavenumber is set to $k_0\rho^{-1/2} = 2.5$.}
	\label{app_fig:DOS_TM_N}
\end{figure*}

\begin{figure*}[t]
	\centering
	\includegraphics[width=\linewidth]{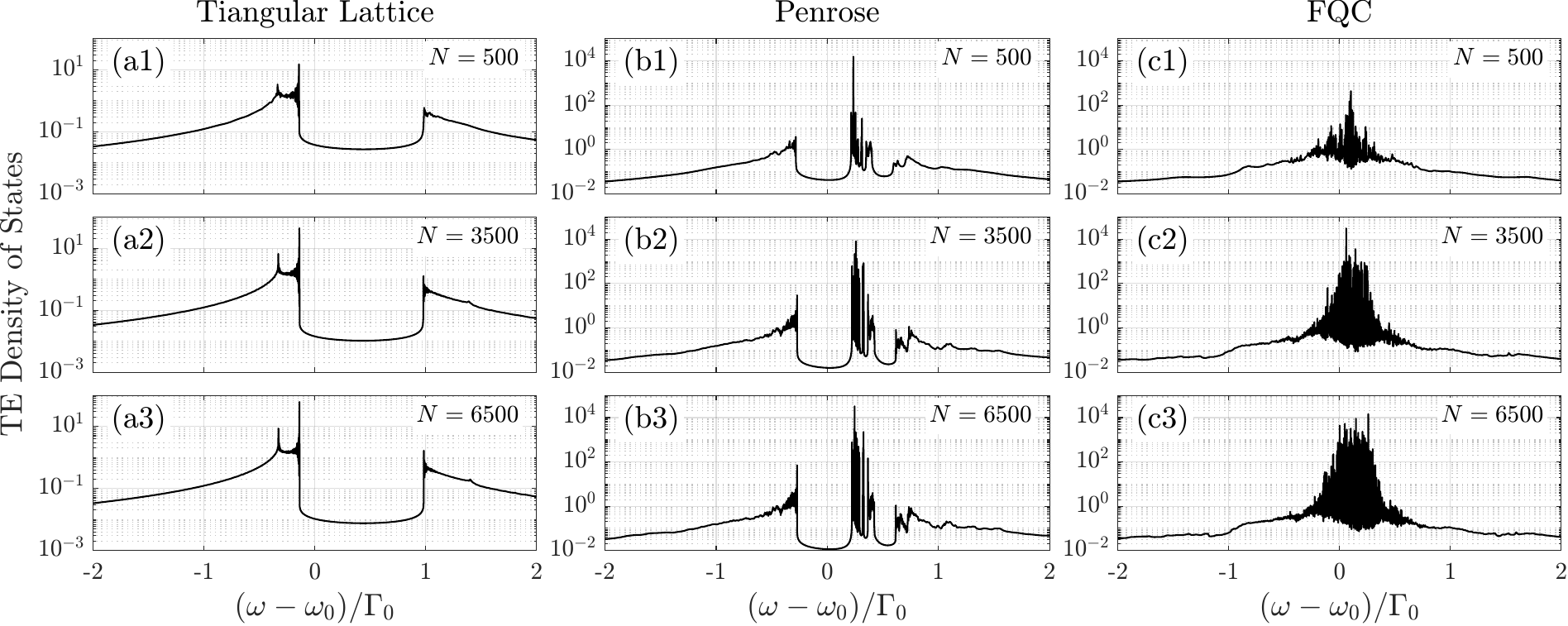}
	\caption{TE DOS as a function of the normalized angular frequency $(\omega-\omega_0)/\Gamma_0$ for different numbers of dipoles $N$. Panels (a1)--(a3), (b1)--(b3), and (c1)--(c3) show the TE DOS for the triangular lattice, Penrose, and FQC structures, respectively, evaluated at $N = 500$, $3500$, and $6500$. The resolution in $(\omega-\omega_0)/\Gamma_0$ is $10^{-7}$, and the normalized wavenumber is set to $k_0\rho^{-1/2} = 4.4$.}
	\label{app_fig:DOS_TE_N}
\end{figure*}

To verify that our numerical results are converged with respect to the system size, Figs.~\ref{app_fig:DOS_TM_N} and \ref{app_fig:DOS_TE_N} show the finite-size scaling of the TM ($k_0\rho^{-1/2} = 2.5$) and TE ($k_0\rho^{-1/2} = 4.4$) DOS for $N = 500$, $3500$, and $6500$ dipoles.
In both polarizations, the overall spectral profiles stabilize as $N$ increases from $3500$ to $6500$, confirming that $N = 6500$ is sufficient to accurately capture the bulk spectral properties of all three geometries.
Specifically, in the TM case (Fig.~\ref{app_fig:DOS_TM_N}), the spectral gap remains robust and well-defined across all three structures. In the TE case (Fig.~\ref{app_fig:DOS_TE_N}), the band gap persists in the triangular and Penrose arrays, whereas the FQC spectrum consistently remains gapless and populated by a dense forest of sharp resonant modes.

\begin{figure*}[t]
	\centering
	\includegraphics[width=\linewidth]{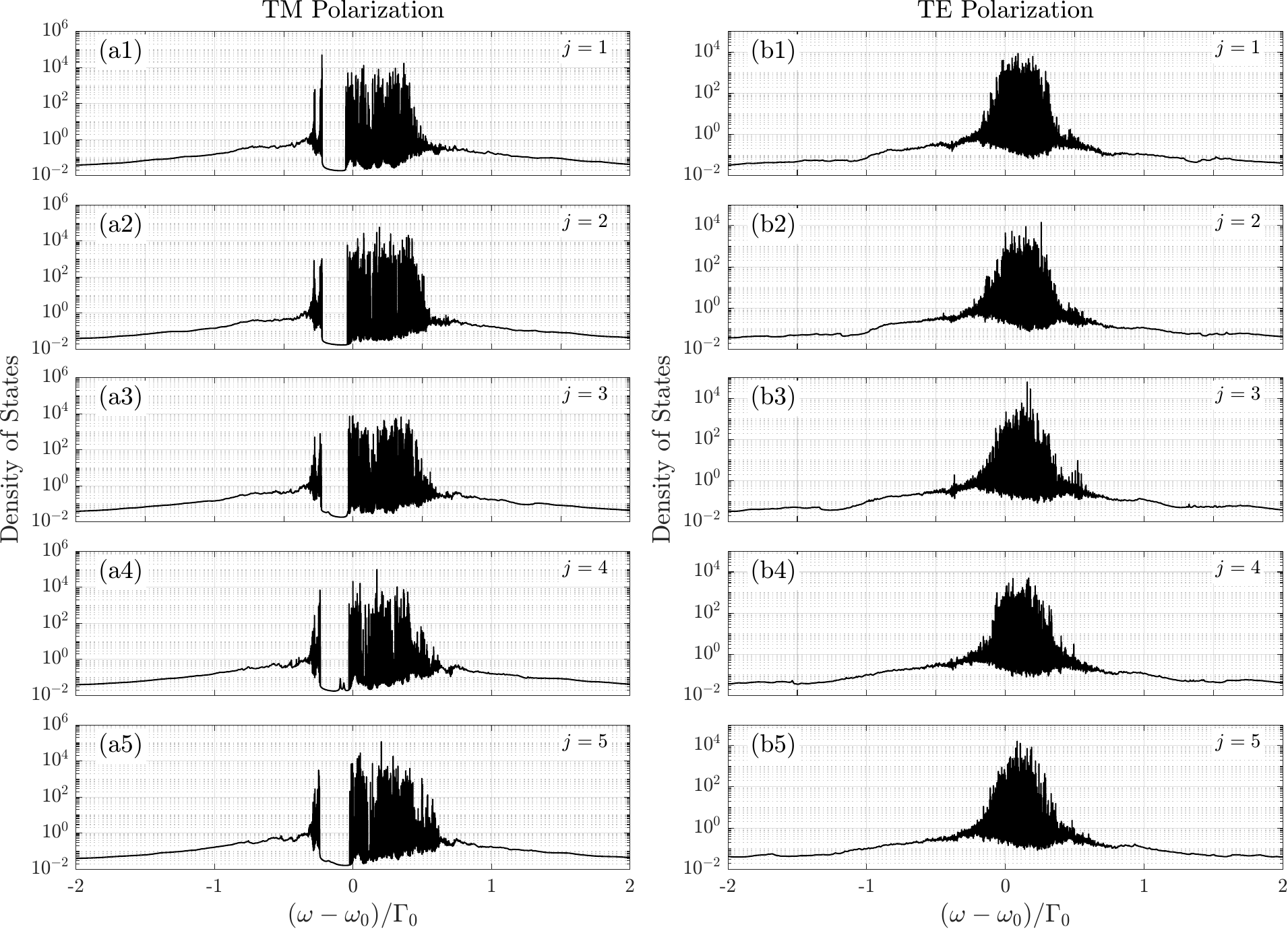}
	\caption{(a1)--(a5) TM DOS and (b1)--(b5) TE DOS as a function of the normalized angular frequency $(\omega-\omega_0)/\Gamma_0$ for different FQC realizations with $j = [1, 2, 3, 4, 5]$. The resolution in $(\omega-\omega_0)/\Gamma_0$ is $10^{-7}$, the number of dipoles is $N = 6500$, and the normalized wavenumber is set to $k_0\rho^{-1/2} = 2.5$ for TM polarization and $k_0\rho^{-1/2} = 4.4$ for TE polarization.}
	\label{app_fig:DOS_k}
\end{figure*}

We further assess the robustness of the FQC spectral features across different structural realizations parameterized by $j \in \{1,2,3,4, 5\}$ (Fig.~\ref{app_fig:DOS_k}). Although minor variations appear in the fine structure of individual resonant peaks, the hallmark optical properties remain invariant across all realizations: a clear photonic band gap flanked by sharp band-edge localized modes persists for TM polarization [Figs.~\ref{app_fig:DOS_k}(a1)--(a5)], while the absence of a spectral gap is consistently observed for TE polarization [Figs.~\ref{app_fig:DOS_k}(b1)--(b5)].

\section{Local Density of States (LDOS) Analysis}
\label{app:LDOS}

\begin{figure*}[t]
	\centering
	\includegraphics[width=\linewidth]{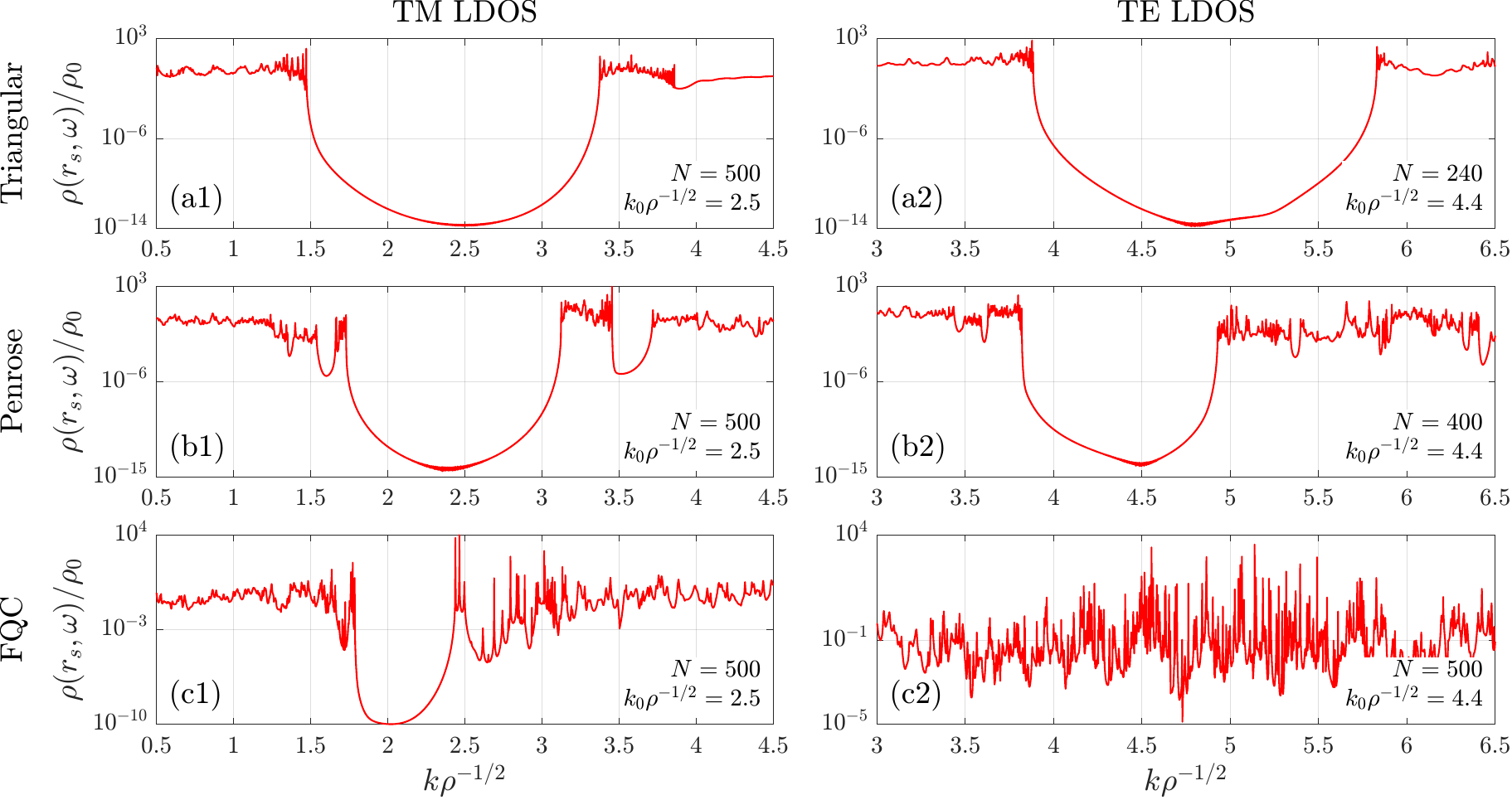}
	\caption{TM and TE Local Density of States (LDOS) distributions for the three investigated structures. Panels in the left column (a1, b1, c1) display the TM LDOS, while panels in the right column (a2, b2, c2) show the TE LDOS. The rows correspond to the triangular lattice (a1, a2), Penrose (b1, b2), and FQC (c1, c2) structures. The vertical axis represents the normalized LDOS $\rho(r_s, \omega)/\rho_0$ on a logarithmic scale, plotted as a function of $k\rho^{-1/2}$. For TM polarization, $k_0\rho^{-1/2}=2.5$ and $N=500$ for all structures. For TE polarization, $k_0\rho^{-1/2}=4.4$ for all structures, with $N=240$ for the triangular lattice, $N=400$ for the Penrose structure, and $N=500$ for the FQC structure, and the dipole orientation is set to $p = [p_0, p_0]/\sqrt{2}$. The resolution in $k\rho^{-1/2}$ is $4\times10^{-5}$.}
	\label{app_fig:LDOS}
\end{figure*}

To independently corroborate the spectral gap behavior observed in the global DOS, Fig.~\ref{app_fig:LDOS} presents the normalized TM and TE Local Density of States (LDOS), $\rho(r_s, \omega)/\rho_0$, evaluated as a function of $k\rho^{-1/2}$ for the triangular lattice, Penrose, and FQC arrays. In agreement with the DOS results, TM polarization [Figs.~\ref{app_fig:LDOS}~(a1), (b1), and (c1)] exhibits a pronounced LDOS suppression---indicative of a complete spectral gap---in all three structures. Conversely, under TE polarization [Figs.~\ref{app_fig:LDOS}~(a2), (b2), and (c2)], a deep LDOS gap is observed exclusively in the triangular lattice and the Penrose quasicrystal, whereas the FQC array displays a continuous distribution of strongly fluctuating peaks without any gap formation.

Note that while all TM LDOS calculations are performed with $N = 500$ dipoles, the array size in the TE calculations is adjusted according to the structure ($N = 240$ for the triangular lattice, $N = 400$ for the Penrose quasicrystal, and $N = 500$ for the FQC). This adjustment is required because the exceptionally deep TE band gaps in the triangular and Penrose structures drive the normalized LDOS below the double-precision floating-point limit ($\sim 10^{-15}\text{--}10^{-16}$) when $N = 500$, introducing numerical inaccuracies in standard matrix-inversion solvers. Selecting smaller $N$ for these two geometries maintains the minimum LDOS within reliable double-precision accuracy while unambiguously resolving the spectral gap.

\section{Thouless Conductance, Complex Eigenvalues, and TE Level-Spacing Statistics}
\label{app:Spectral_Transport}

\begin{figure}[t]
    \centering
    \includegraphics[width=\linewidth]{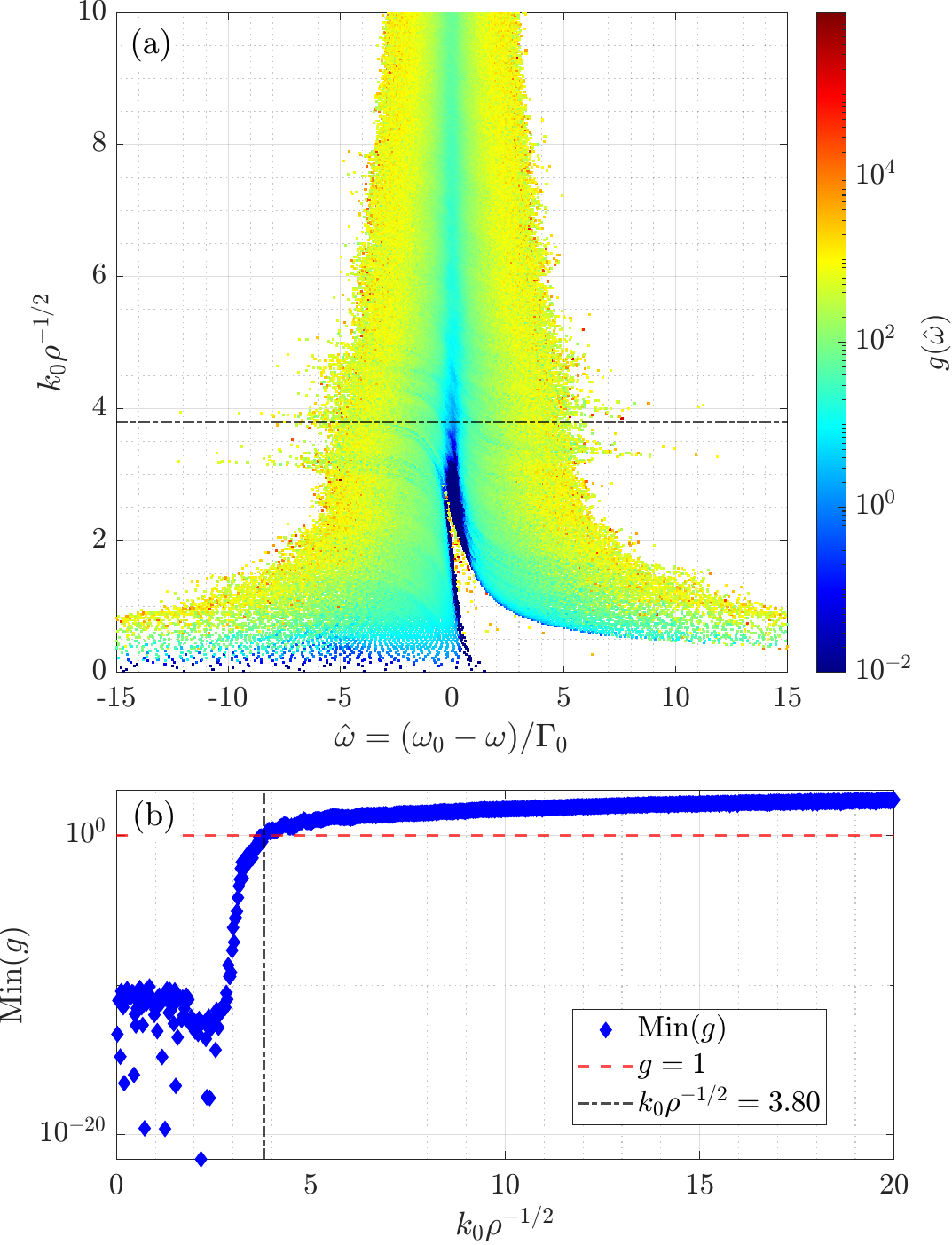}
    \caption{Thouless conductance analysis of the TM Green's matrix for the FQC dipole array ($N = 6500$). (a) Two-dimensional map of the Thouless conductance $g(\hat{\omega})$ (logarithmic color scale) as a function of the normalized frequency detuning $\hat{\omega} = (\omega_0 - \omega)/\Gamma_0$ and the normalized wavenumber $k_0\rho^{-1/2}$. The horizontal black dash-dotted line indicates the threshold $k_0\rho^{-1/2} = 3.80$. (b) Spectral minimum of the Thouless conductance, $\mathrm{min}(g)$ (blue diamonds), as a function of $k_0\rho^{-1/2}$. The horizontal red dashed line marks the localization threshold $g = 1$, while the vertical black dash-dotted line identifies the transition point at $k_0\rho^{-1/2} = 3.80$ below which $\mathrm{min}(g) < 1$, signaling the onset of localized modes.}
    \label{app_fig:TM_TCmap}
\end{figure}

\begin{figure}[t]
	\centering
	\includegraphics[width=\linewidth]{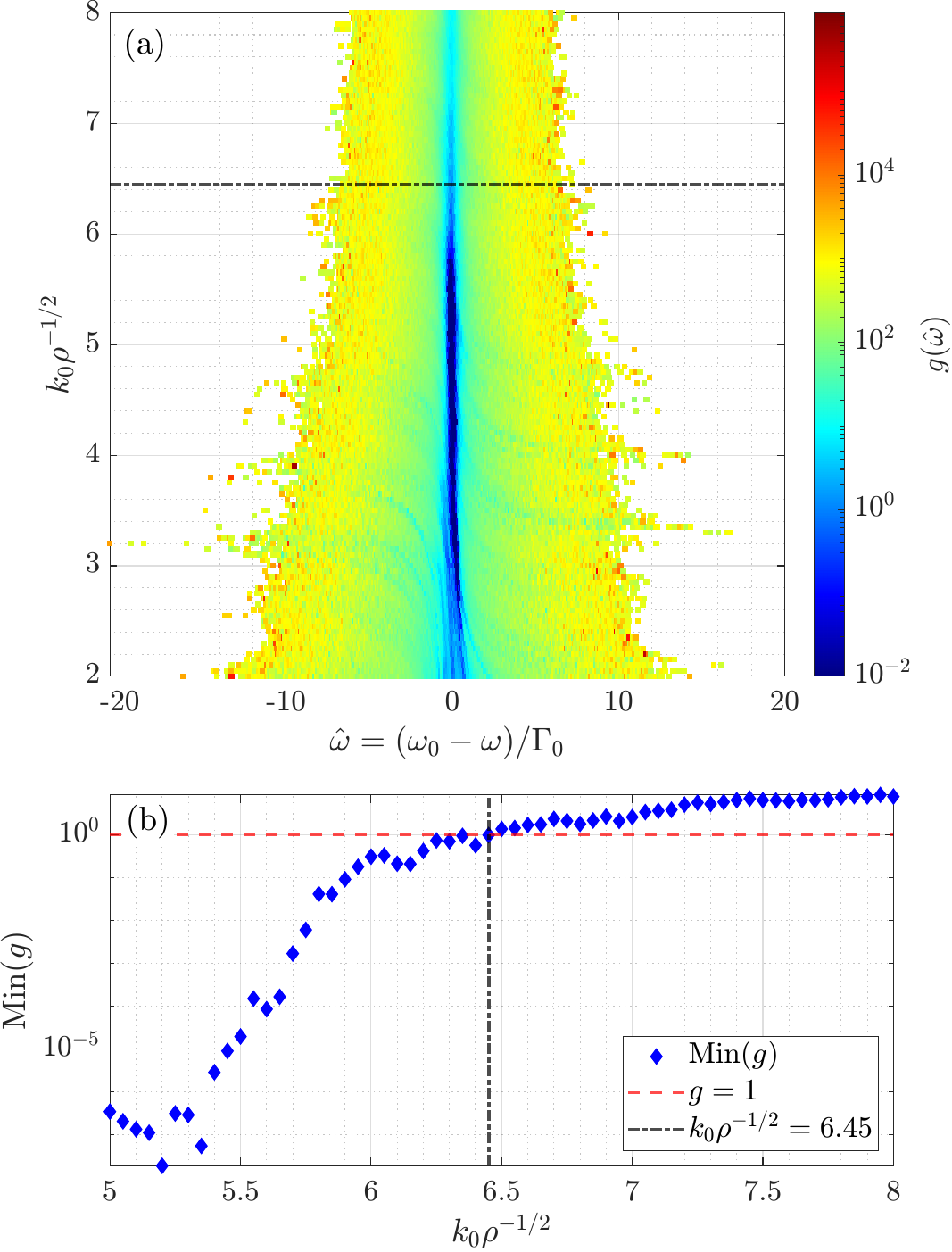}
	\caption{Thouless conductance analysis of the TE Green's matrix for the FQC dipole array ($N = 6500$). (a) Two-dimensional map of the Thouless conductance $g(\hat{\omega})$ (logarithmic color scale) as a function of the normalized frequency detuning $\hat{\omega} = (\omega_0 - \omega)/\Gamma_0$ and the normalized wavenumber $k_0\rho^{-1/2}$. The horizontal black dash-dotted line indicates the threshold $k_0\rho^{-1/2} = 6.45$. (b) Spectral minimum of the Thouless conductance, $\mathrm{min}(g)$ (blue diamonds), as a function of $k_0\rho^{-1/2}$. The horizontal red dashed line marks the localization threshold $g = 1$, while the vertical black dash-dotted line identifies the transition point at $k_0\rho^{-1/2} = 6.45$ below which $\mathrm{min}(g) < 1$, signaling the onset of localized modes.}
	\label{app_fig:TE_TCmap}
\end{figure}

To pinpoint the onset of wave localization in the FQC dipole array ($N = 6500$), Figs.~\ref{app_fig:TM_TCmap} and \ref{app_fig:TE_TCmap} map the Thouless conductance $g(\hat{\omega})$ across the $(\hat{\omega}, k_0\rho^{-1/2})$ plane and track its spectral minimum, $\mathrm{min}(g)$, as a function of $k_0\rho^{-1/2}$ for TM and TE polarizations, respectively. In both cases, $\mathrm{min}(g)$ drops sharply below the localization threshold $g = 1$ as $k_0\rho^{-1/2}$ decreases (i.e., as the optical density increases). Notably, the transition occurs at a significantly higher normalized wavenumber for TE polarization ($k_0\rho^{-1/2} = 6.45$) than for TM polarization ($k_0\rho^{-1/2} = 3.80$), indicating that localized modes emerge at lower optical densities in the TE regime.

\begin{figure*}[t]
    \centering
    \includegraphics[width=\linewidth]{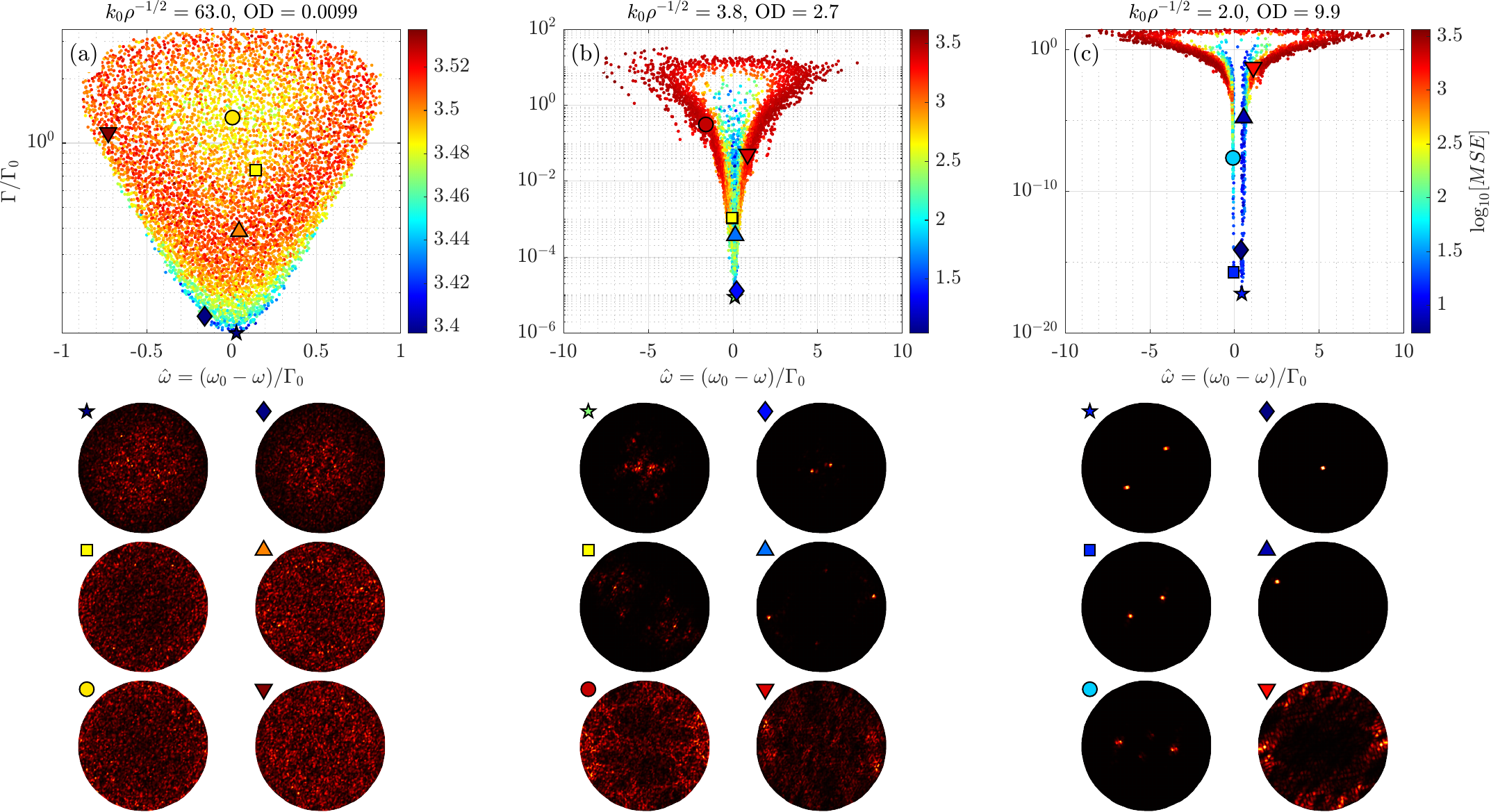}
    \caption{Complex eigenvalue distributions of the TM Green's matrix and representative eigenmodes for the FQC dipole array ($N = 6500$) across three scattering regimes: (a) low ($k_{0}\rho^{-1/2} = 63.0$, $\mathrm{OD} = 0.0099$), (b) intermediate ($k_{0}\rho^{-1/2} = 3.8$, $\mathrm{OD} = 2.7$), and (c) high ($k_{0}\rho^{-1/2} = 2.0$, $\mathrm{OD} = 9.9$) optical density. The top panels show the complex eigenvalues in the $(\hat{\omega}, \Gamma/\Gamma_0)$ plane, color-coded according to $\log_{10}|\mathrm{MSE}|$. Below each spectrum, six representative spatial intensity profiles of the corresponding eigenvectors are displayed. Each mode is identified by a distinct symbol (star, diamond, square, upward triangle, circle, and downward triangle) marking its spectral position in the top panel, while the symbol color encodes its $\log_{10}|\mathrm{MSE}|$ value according to the respective color bar, highlighting the transition from uniformly delocalized modes in (a) to the coexistence of strongly localized and extended modes in (b) and (c).}
    \label{app_fig:TM_Eigen}
\end{figure*}

Figure~\ref{app_fig:TM_Eigen} provides a detailed visualization of the TM complex eigenvalue spectra alongside six representative spatial intensity profiles of the corresponding eigenvectors across the three scattering regimes. At low optical density [$k_0\rho^{-1/2} = 63.0$, $\mathrm{OD} = 0.0099$; Fig.~\ref{app_fig:TM_Eigen}~(a)], no localized states exist and all selected eigenmodes are uniformly delocalized across the array, characterized by large modal spatial extent (MSE) values. As the optical density increases (i.e., decreasing $k_0\rho^{-1/2}$), strongly localized, long-lived subradiant states progressively emerge [Fig.~\ref{app_fig:TM_Eigen}~(b)]. At high optical density [$k_0\rho^{-1/2} = 2.0$, $\mathrm{OD} = 9.9$; Fig.~\ref{app_fig:TM_Eigen}~(c)], a clear spectral gap opens in the complex eigenvalue distribution, with tightly confined localized modes populating the band edges and coexisting with more extended states.

\begin{figure*}[t]
	\centering
	\includegraphics[width=\linewidth]{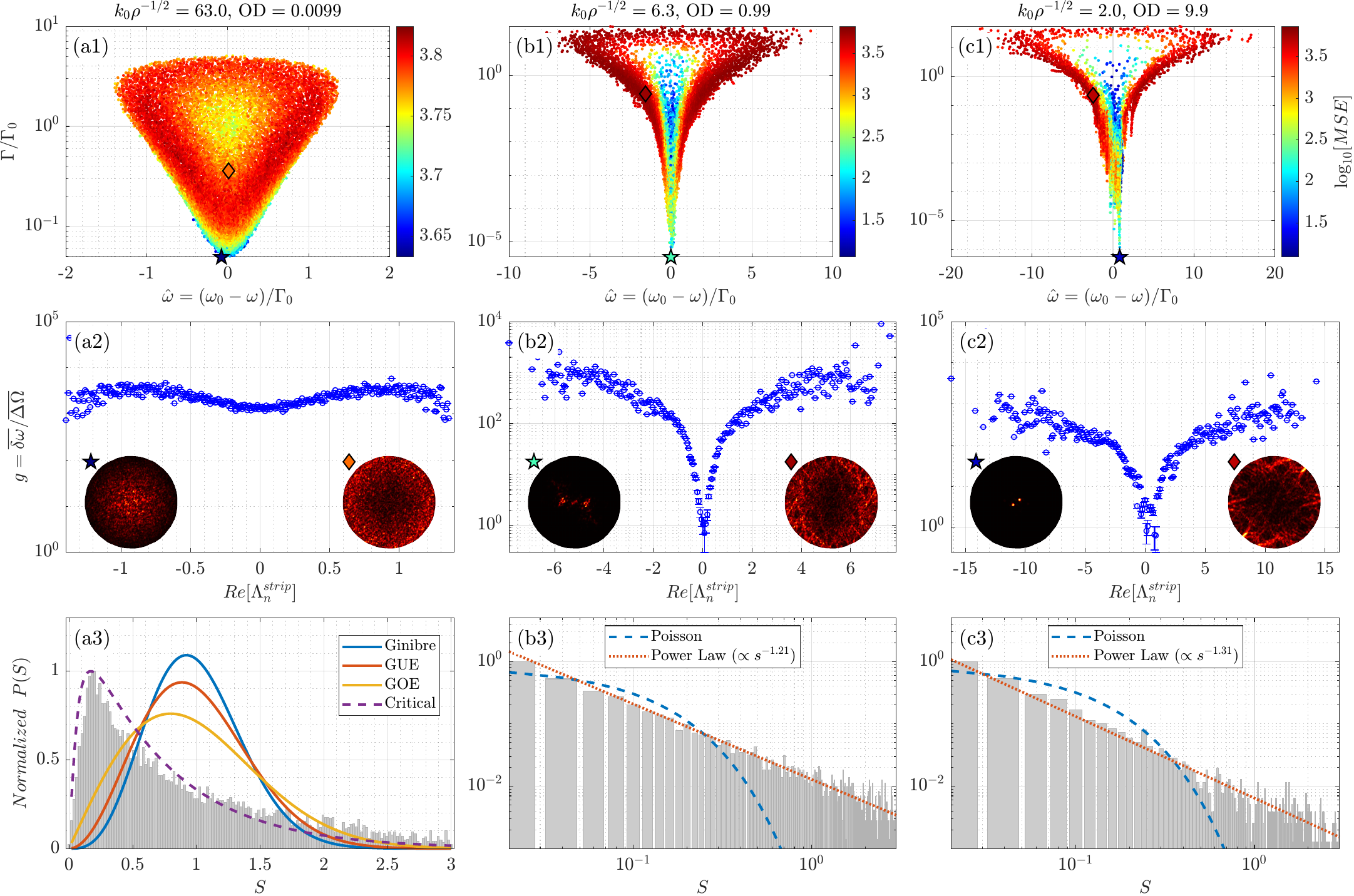}
    \caption{Spectral and transport analysis of the TE Green's matrix for the FQC dipole array ($N = 6500$) across three scattering regimes: low ($k_{0}\rho^{-1/2} = 63.0$, $\mathrm{OD} = 0.0099$), intermediate ($k_{0}\rho^{-1/2} = 6.3$, $\mathrm{OD} = 0.99$), and high ($k_{0}\rho^{-1/2} = 2.0$, $\mathrm{OD} = 9.9$) optical density. (a1), (b1), and (c1) Distributions of the complex eigenvalues in the $(\hat{\omega}, \Gamma/\Gamma_0)$ plane, color-coded by $\log_{10}|\mathrm{MSE}|$ of the corresponding eigenvectors. (a2), (b2), and (c2) Thouless conductance $g = \overline{\delta\omega}/\overline{\Delta\Omega}$ as a function of $\mathrm{Re}[\Lambda_n^{\mathrm{strip}}]$. The insets show the spatial profiles of two representative eigenmodes for each regime, whose spectral positions are indicated by the corresponding star and diamond markers in (a1)--(c1). (a3), (b3), and (c3) Normalized nearest-neighbor level-spacing distributions $P(S)$. In (a3), the numerical histogram is compared with the Ginibre (blue solid), GUE (red solid), and GOE (yellow solid) RMT ensembles, as well as with the critical statistics fit (dashed curve). In (b3) and (c3), shown on a log-log scale, the distributions are compared with Poisson statistics (blue dashed curves) and fitted by inverse power-law scalings $P(S) \propto S^{-\gamma}$ (red dotted lines) with $\gamma = 1.21$ and $\gamma = 1.31$, respectively.}
	\label{app_fig:TE_Eigen_Thouless_LevelSpacing}
\end{figure*}

Finally, Fig.~\ref{app_fig:TE_Eigen_Thouless_LevelSpacing} presents the TE counterpart of the spectral and transport analysis shown for TM polarization in Fig.~\ref{fig:TM_Eigen_Thouless_LevelSpacing}. Overall, the TE Green's matrix exhibits a qualitatively similar transition from diffusive transport at low optical density ($k_0\rho^{-1/2} = 63.0$, $\mathrm{OD} = 0.0099$)---where $g \gg 1$, eigenmodes are delocalized, and $P(S)$ is best captured by the critical statistics model rather than canonical Ginibre, GUE, or GOE ensembles [Figs.~\ref{app_fig:TE_Eigen_Thouless_LevelSpacing}~(a1)--(a3)]---to a localization regime at intermediate ($k_0\rho^{-1/2} = 6.3$, $\mathrm{OD} = 0.99$) and high ($k_0\rho^{-1/2} = 2.0$, $\mathrm{OD} = 9.9$) optical densities [Figs.~\ref{app_fig:TE_Eigen_Thouless_LevelSpacing}~(b1)--(c3)]. In these stronger scattering regimes, $g$ drops below unity near $\hat{\omega} \approx 0$, strongly localized modes emerge, and level repulsion is replaced by inverse power-law level clustering, $P(S) \propto S^{-\gamma}$, with $\gamma = 1.21$ and $\gamma = 1.31$, respectively. In both cases, the resulting anomalous transport exponent $\nu = (\gamma - 1)/d$ (with $d = 2$) remains well below $0.5$, confirming subdiffusive wave propagation. However, a key distinction emerges at high optical density [$k_0\rho^{-1/2} = 2.0$; Fig.~\ref{app_fig:TE_Eigen_Thouless_LevelSpacing}~(c1)]: unlike the TM spectrum, the TE complex eigenvalue cloud remains gapless, and the most long-lived resonant modes exhibit normalized decay rates $\Gamma/\Gamma_0$ on the order of $10^{-6}$ (compared to $\sim 10^{-20}$ in the TM case), consistent with the absence of a TE band gap observed in Figs.~\ref{app_fig:TE_DOS_map} and \ref{app_fig:LDOS}.

\section{Density of States via the Green's Matrix Method\label{app:DOS_gmatrix}}

\subsection{Theoretical Framework}
To compute the Density of States (DOS) for open systems of $N$ point scatterers, we employ an effective non-Hermitian Hamiltonian approach based on the Green's matrix formalism. This method allows us to extract the collective scattering modes (quasimodes) and their respective lifetimes by solving an eigenvalue problem. The system is physically characterized by the coordinates of the scatterers $\mathbf{r}_j$, an effective area $A$, and a point density $\rho = N/A$. The characteristic wave vector in vacuum is denoted as $k_0$.

\subsection{Transverse Magnetic Polarization}
For Transverse Magnetic (TM) polarized light, where the electric field is strictly out-of-plane, the wave propagation is treated as a 2D scalar problem. The system is thus fully described by an $N \times N$ non-Hermitian matrix $\hat{G}^{\text{TM}}$. The off-diagonal elements govern the propagation of scalar waves between scatterer $i$ and scatterer $j$ in free space, defined as \cite{caze2013strong, skolnick2026structural, monsarrat2022pseudogap}:
\begin{equation} \label{eq:G_TM_offdiag}
    G_{ij}^{\text{TM}} = i H_0^{(1)}(k_0 r_{ij}) \quad \text{for } i \neq j,
\end{equation}
where $r_{ij} = |\mathbf{r}_i - \mathbf{r}_j|$ is the Euclidean distance between the scatterers, and $H_0^{(1)}$ is the zeroth-order Hankel function of the first kind.

To account for the natural radiative decay and the unshifted resonance frequency of an isolated scatterer, the diagonal elements are enforced to be purely imaginary:
\begin{equation} \label{eq:G_TM_diag}
    G_{jj}^{\text{TM}} = i.
\end{equation}
It is important to note a fundamental normalization difference relative to the physical 2D free-space Green's function, which typically carries a prefactor of $i/4$ \cite{caze2013strong, monsarrat2022pseudogap}. To map the physical propagator to the dimensionless matrix formalism established by Skipetrov \cite{skipetrov2020finite}---where the self-energy imaginary part must strictly evaluate to $1$ ($\text{Im}(G_{jj}) = 1$) to yield the correct single-dipole decay rate $\Gamma_0$---we must scale the entire physical Green's function by a factor of $4$. This mathematical scaling ensures that the eigenvalues directly provide the dimensionless physical quantities without requiring additional adjustments.

\subsection{Transverse Electric Polarization}
For Transverse Electric (TE) polarized light, the electric field lies in the plane of the scatterers, necessitating a fully vectorial treatment. The system is therefore described by a larger $2N \times 2N$ dyadic Green's matrix $\hat{G}^{\text{TE}}$, which accounts for the coupled in-plane field components (e.g., $x$ and $y$).

The interaction between scatterer $i$ and scatterer $j$ is captured by a $2 \times 2$ off-diagonal block defined as \cite{monsarrat2022pseudogap, skolnick2026structural}:
\begin{equation} \label{eq:G_TE_offdiag}
    \mathbf{G}_{ij}^{\text{TE}} = 2i\left[F_1(k_0 r_{ij}) \mathbf{I}_{2\times 2} - F_2(k_0 r_{ij}) (\mathbf{\hat{r}}_{ij} \otimes \mathbf{\hat{r}}_{ij})\right],
\end{equation}
where $\mathbf{I}_{2\times 2}$ is the $2 \times 2$ identity matrix, $\mathbf{\hat{r}}_{ij} = (\mathbf{r}_i - \mathbf{r}_j)/r_{ij}$ is the in-plane unit vector connecting the two scatterers, and $\otimes$ denotes the outer product. The scalar functions $F_1(\xi)$ and $F_2(\xi)$ dictate the vector wave scattering dynamics and are explicitly given by:
\begin{equation} \label{eq:F1_func}
    F_1(\xi) = H_0^{(1)}(\xi) - \frac{H_1^{(1)}(\xi)}{\xi},
\end{equation}
\begin{equation} \label{eq:F2_func}
    F_2(\xi) = H_0^{(1)}(\xi) - 2\frac{H_1^{(1)}(\xi)}{\xi},
\end{equation}
with $H_1^{(1)}$ being the first-order Hankel function of the first kind.

Consistent with the scalar TM case, the self-interaction terms are normalized to preserve the fundamental resonance features of the isolated scatterer. Thus, the diagonal $2 \times 2$ blocks are defined as:
\begin{equation} \label{eq:G_TE_diag}
    \mathbf{G}_{jj}^{\text{TE}} = i \mathbf{I}_{2\times 2}.
\end{equation}
This rigorous vectorial approach accurately models the complex dipole-dipole interactions for TE waves, and has been recently utilized to compute the Inverse Participation Ratio (IPR) and map the TE DOS for stealthy hyperuniform and triangular structural arrays \cite{monsarrat2022pseudogap}.

\subsection{Spectral Analysis and DOS Normalization}
The complex eigenvalues $\Lambda_m$ are obtained by diagonalizing the corresponding Green's matrix:
\begin{equation} \label{eq:eigenproblem}
    \hat{G} \mathbf{\psi}_m = \Lambda_m \mathbf{\psi}_m,
\end{equation}
where the total number of modes is $M = N$ for TM polarization and $M = 2N$ for TE polarization. These eigenvalues encode both the resonance frequencies $\omega_m$ and the decay rates $\Gamma_m$ of the system's quasimodes. Following the standard dimensionless notation \cite{skipetrov2020finite, skolnick2026structural}, we define the normalized frequency shift $\nu_m$ and the normalized decay rate $\gamma_m$ as:
\begin{equation} \label{eq:nu_m}
    \nu_m = \frac{\omega_m - \omega_0}{\Gamma_0} = -0.5 \, \text{Re}(\Lambda_m),
\end{equation}
\begin{equation} \label{eq:gamma_m}
    \gamma_m = \frac{\Gamma_m}{\Gamma_0} = \text{Im}(\Lambda_m).
\end{equation}
Finally, the total normalized Density of States $\mathcal{N}(\nu)$ is computed by superimposing the Lorentzian line shapes corresponding to all independent quasimodes \cite{skipetrov2020finite, skolnick2026structural}:
\begin{equation} \label{eq:dos_nu}
    \mathcal{N}(\nu) = \frac{1}{M\pi} \sum_{m=1}^{M} \frac{(\gamma_m / 2)}{(\nu - \nu_m)^2 + (\gamma_m / 2)^2}.
\end{equation}
Because the area under each Lorentzian curve with respect to the normalized frequency $\nu$ is exactly $\pi$, the prefactor $1/(M\pi)$ strictly normalizes the distribution such that the continuous integral over all normalized frequencies intrinsically equals unity:
\begin{equation} \label{eq:integral}
    \int_{-\infty}^{\infty} \mathcal{N}(\nu) \, d\nu = 1.
\end{equation}
Consequently, further numerical normalization is unnecessary \cite{skipetrov2020finite}.

\section{Calculation of the Local Density of States\label{app:LDOS2}}

\subsection{Theoretical Framework and Scatterer Properties}
To calculate the Local Density of States (LDOS) at a specific source position $\mathbf{r}_S$ within a two-dimensional open array of $N$ point scatterers, we evaluate the interaction between a source dipole $\mathbf{p}$ located at $\mathbf{r}_S$ and the surrounding scattering environment. Within the Foldy-Lax multiple scattering framework, each discrete point scatterer is mathematically characterized by its electric polarizability $\alpha(\omega)$ \cite{caze2013strong, skolnick2026structural}:
\begin{equation} \label{eq:polarizability}
    \alpha(\omega) = \frac{1}{k^2} \frac{2\Gamma_0}{\omega_0 - \omega - i\Gamma_0/2},
\end{equation}
where $k = \omega/c$ is the free-space wavenumber, $\omega_0$ is the resonance angular frequency, and $\Gamma_0$ is the natural radiative linewidth. This formulation describes non-absorbing scatterers and strictly satisfies the optical theorem and energy conservation \cite{caze2013strong}. To ensure that the scattering cross-section of the individual particles remains essentially constant across the broad spectral range investigated in our numerical simulations \cite{caze2013strong, skolnick2026structural}, we impose a strongly overdamped condition, $\Gamma_0 = 100\,\omega_0 \gg \omega_0$.

\subsection{Transverse Magnetic Polarization}
For TM-polarized light, the electric field is treated as a scalar quantity oscillating perpendicular to the 2D plane. The propagation of this scalar field in free space is governed by the physical 2D vacuum Green's function \cite{caze2013strong, skolnick2026structural,monsarrat2022pseudogap}:
\begin{equation} \label{eq:G0_TM}
    G_0^{\text{TM}}(\mathbf{r}_i, \mathbf{r}_j, \omega) = \frac{i}{4} H_0^{(1)}(k_0|\mathbf{r}_i - \mathbf{r}_j|).
\end{equation}
Note that this physical propagator differs from the dimensionless matrix elements defined in Eq.~\eqref{eq:G_TM_offdiag} by a factor of $1/4$, which is necessary here to properly recover the physical scattered fields.

To evaluate the LDOS, the local exciting field $E_i$ on each scatterer $i$ is obtained by rigorously solving the system of $N$ self-consistent Foldy-Lax multiple scattering equations \cite{caze2013strong, skolnick2026structural}:
\begin{equation} \label{eq:Ei_TM}
    E_i = \mu_0 \omega^2 G_0^{\text{TM}}(\mathbf{r}_i, \mathbf{r}_S, \omega) p + k^2 \alpha(\omega) \sum_{j \neq i} G_0^{\text{TM}}(\mathbf{r}_i, \mathbf{r}_j, \omega) E_j.
\end{equation}
After solving this linear system for the local fields on all individual scatterers, the total scattered field $E_{sca}$ returning to the origin $\mathbf{r}_S$ is computed as:
\begin{equation} \label{eq:Esca_TM}
    E_{sca} = k^2 \alpha(\omega) \sum_{i} G_0^{\text{TM}}(\mathbf{r}_S, \mathbf{r}_i, \omega) E_i.
\end{equation}
The normalized TM LDOS $\rho^{\text{TM}}(\mathbf{r}_S, \omega)/\rho^{\text{TM}}_0$, which corresponds to the Purcell factor, is then extracted directly from the imaginary part of the scattered field evaluated at the source position \cite{skolnick2026structural}:
\begin{equation} \label{eq:rho_TM}
    \frac{\rho^{\text{TM}}(\mathbf{r}_S, \omega)}{\rho^{\text{TM}}_0} = \frac{\frac{1}{4}+\Im\left[\frac{E_{sca}}{\mu_0 \omega^2 p}\right]}{\frac{1}{4}},
\end{equation}
where $\rho^{\text{TM}}_0$ represents the 2D vacuum TM LDOS.

\subsection{Transverse Electric Polarization}
In the TE polarization case, the electric \textcolor{black}{dipoles} oscillate within the scattering plane, requiring a fully vectorial treatment. The scalar Green's function is systematically replaced by the $2 \times 2$ dyadic vacuum Green's tensor $\mathbf{G}_0^{\text{TE}}(\mathbf{r}_i, \mathbf{r}_j, \omega)$. The spatial coupling between a scatterer at $\mathbf{r}_i$ and one at $\mathbf{r}_j$ is given by:
\begin{equation} \label{eq:G0_TE}
    \mathbf{G}_0^{\text{TE}}(\mathbf{r}_i, \mathbf{r}_j, \omega) = \frac{i}{4} \left[ F_1(k_0 r_{ij}) \mathbf{I}_{2\times 2} - F_2(k_0 r_{ij}) (\mathbf{\hat{r}}_{ij} \otimes \mathbf{\hat{r}}_{ij}) \right].
\end{equation}
The scalar functions $F_1(\xi)$ and $F_2(\xi)$, which map the vectorial wave propagation dynamics, are explicitly defined in Eqs.~\eqref{eq:F1_func} and \eqref{eq:F2_func}. Note that this physical propagator differs from the dimensionless matrix elements defined in Eq.~\eqref{eq:G_TE_offdiag} by a factor of $1/8$, which is necessary here to properly recover the physical scattered fields.

The self-consistent multiple scattering equations are correspondingly generalized to account for these vectorial interactions:
\begin{equation} \label{eq:Ei_TE}
    \mathbf{E}_i = \mu_0 \omega^2 \mathbf{G}_0^{\text{TE}}(\mathbf{r}_i, \mathbf{r}_S, \omega) \mathbf{p} + k^2 \alpha(\omega) \sum_{j \neq i} \mathbf{G}_0^{\text{TE}}(\mathbf{r}_i, \mathbf{r}_j, \omega) \mathbf{E}_j.
\end{equation}
After solving this $2N \times 2N$ linear system for the coupled in-plane field components, the scattered field returning to $\mathbf{r}_S$ is evaluated:
\begin{equation} \label{eq:Esca_TE}
    \mathbf{E}_{sca} = k^2 \alpha(\omega) \sum_{i} \mathbf{G}_0^{\text{TE}}(\mathbf{r}_S, \mathbf{r}_i, \omega) \mathbf{E}_i.
\end{equation}
Finally, the normalized TE LDOS $\rho^{\text{TE}}(\mathbf{r}_S, \omega)/\rho^{\text{TE}}_0$ is extracted from the projection of the scattered field onto the source dipole orientation \cite{skolnick2026structural}:
\begin{equation} \label{eq:rho_TE}
    \frac{\rho^{\text{TE}}(\mathbf{r}_S, \omega)}{\rho^{\text{TE}}_0} = \frac{\frac{1}{8}+\Im\left[\frac{\mathbf{E}_{sca}\cdot\mathbf{p}}{\mu_0 \omega^2 |p|^2}\right]}{\frac{1}{8}},
\end{equation}
where $\rho^{\text{TE}}_0$ is the 2D vacuum TE LDOS.

\bibliography{references}

\end{document}